\documentclass[runningheads]{llncs}
\usepackage[T1]{fontenc}
\usepackage{graphicx}
\usepackage{amsmath,amssymb,amsfonts}
\usepackage{algorithmic}
\usepackage{graphicx}
\usepackage{caption}
\usepackage{textcomp}
\usepackage{braket}
\usepackage{xparse}
\usepackage{tensor}
\usepackage{algorithm}

\usepackage{tikz}
\usepackage{pgfplots}
\usepackage{svg}
\usepackage{algorithm}
\usepackage{algorithmic} 
\pgfplotsset{compat=1.18}
\renewenvironment{proof}
{\par\noindent\textbf{Proof.}\ }
{\hfill$\blacksquare$\par}

\begin{document}
\title{Scaling Collaborative and Self-Organizing Agents (CSOAs) for a Wargame Construct}
%
%
\titlerunning{Collaborative and Self-Organizing Agents}
\author{Ying Zhao\inst{1}\orcidID{0000-0001-8350-4033}
\and Charles Zhou\inst{2}\orcidID{0000-0001-9598-015X} \and Timothy Cahoe\inst{1}  }
\authorrunning{Y. Zhao, C. Zhou, and T. Cahoe}
%
\institute{Naval Postgraduate School, Monterey, CA, USA,
\email{yzhao@nps.edu} \\ 
\and 
Quantum Intelligence, Inc., Prunedale, CA,USA,
\email{charles.zhou@quantumii.com}
}
\maketitle              
%
\begin{abstract}
In this paper, we model multiple agents working collaboratively in a peer-to-peer network as cooperative games. We show that collaborative agents can self-organize (CSOA) to reach the best value as a collective system via each agent's unilateral evolution. The methods are based on quantum-mechanics-inspired algorithms such as quantum adiabatic evolution transformation (QAET) and quantum intelligence game (QIG) theory or the QAET-QIG framework.
In this framework, we show CSOAs can consider knowledge or causal graphs, take unilateral moves, and contribute to a global optimization in a peer-to-peer network with minimum communication.
We apply the QAET-QIG framework to a wargame construct that can potentially improve traditional cooperation with values of distributed participation, load balancing, and signature reduction by using mixed CSOAs for a contested logistics scenario.

\end{abstract}

\section{Introduction}
A single agent~\cite{EABO,2-body,stockApplication,eaboApplication}  ingests local data and performs data mining and machine learning. Multiple agents work collaboratively in a peer-to-peer network using peer lists. When agents learn in an unsupervised fashion, they are collaborative and self-organizing agents (CSOAs). We consider the CSOAs' interaction as a quantum superposition and evolution process. Suppose a multi-agent system with agent $l, l=1,...,L$ forms a wave function of superposition as follows:
\begin{equation}
\ket{\psi(t)}=\sum_{l=1}^{L}\lambda_{l}(t)e^{-iE_{l}t}\ket{\psi_l} 
\label{eq:superp}
\end{equation}
In a CSOA network, an agent can be a business unit whose state is represented as a superposition of factors. 
For example, an agent can correspond to a physical or organizational entity such as a ship or port, etc. and its factors are descriptors of that entity:
\begin{equation}
 |\psi_{\text{agent}}\rangle = \sum_k c_{k}|f_k\rangle, 
 \label{agentsup}
\end{equation}
where the factors of \(f_k\) might be availability, capability, location, and neighbor's tasks/actions. $c_k$ is the probability amplitude for each factor.
An agent's measurement can be its match to a mission demand and interaction with other agents.
A team of agents can be further modeled as a superposition of all the agents in the network with a specific energy or clock $E_l$ which is an eigenvalue from a quantum generative matrix/operator $G$. 
\begin{align}
|\psi_{\text{team}}(t)\rangle &= \sum_{l} \lambda_l(t) e^{-iE_l t} |Agent\ l\rangle 
\label{eq:superBlue}\\
&=
e^{-iGt}\ket{\psi_0}
\label{eq:multiagent}
\end{align}
The collective
state is a superposition of agent action impacts with different
amplitudes and phases. Relative phases determine whether these
contributions reinforce or cancel one another, producing constructive
or destructive interference in the collective state. 
The phase $E_lt$ can mean “attention,” “clock,” “availability” or any particular physical mechanism to keep an agent participating in a dynamic fashion. 
 After a wave-like participation assumption, then phase and interference then follow mathematically. 
The relative phase \((E_{l}-E_{j})t\) characterizes the participation relation between agents \(l\) and \(j\). The magnitude represents the strength of an agent's available capability, while relative phase represents how the participation of that capability is aligned with the participation of other agents in the collective response constructively or destructively.

\subsection{Quantum Evolution} 
\begin{figure}[h]
    \centering
    \begin{minipage}{0.48\textwidth}
        \includegraphics[width=\linewidth]{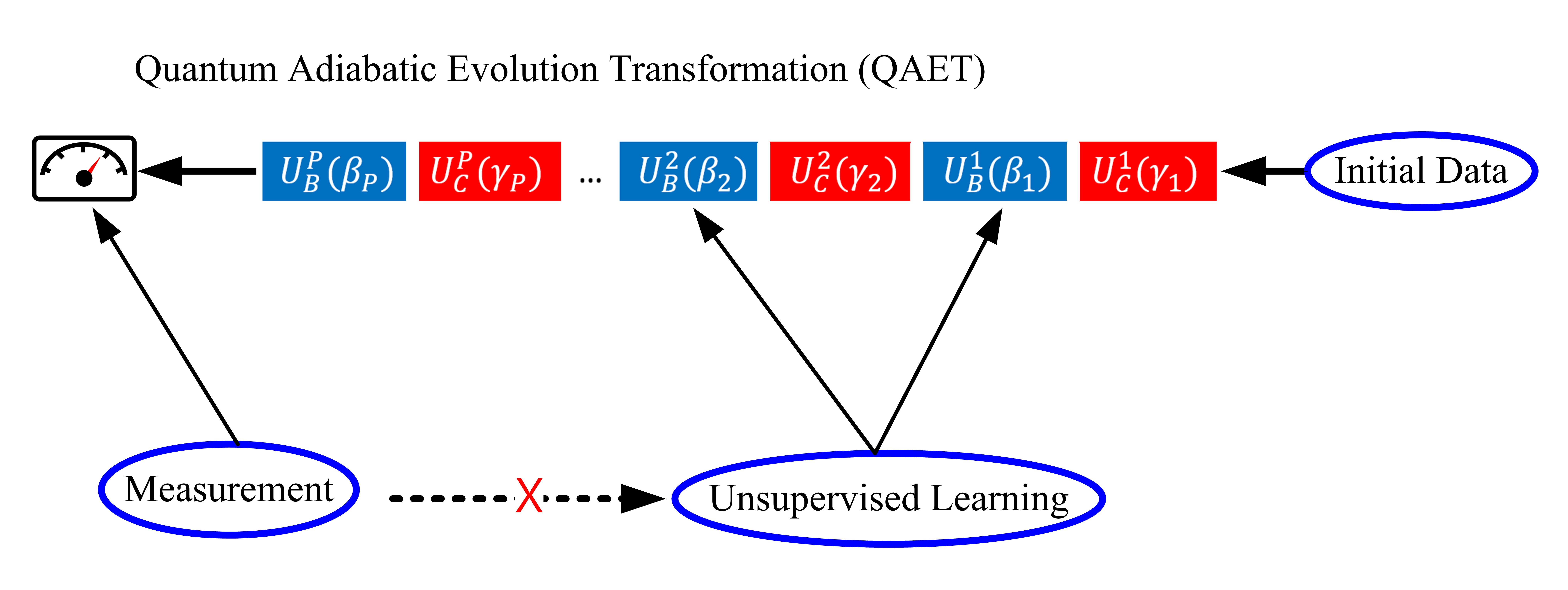}
       \caption{Traditional Quantum Adiabatic Evolution Transformation (QAET)
        }
        \label{fig:traditionalQAET}
    \end{minipage}
    \hfill
    \begin{minipage}{0.48\textwidth}
        \includegraphics[width=\linewidth]{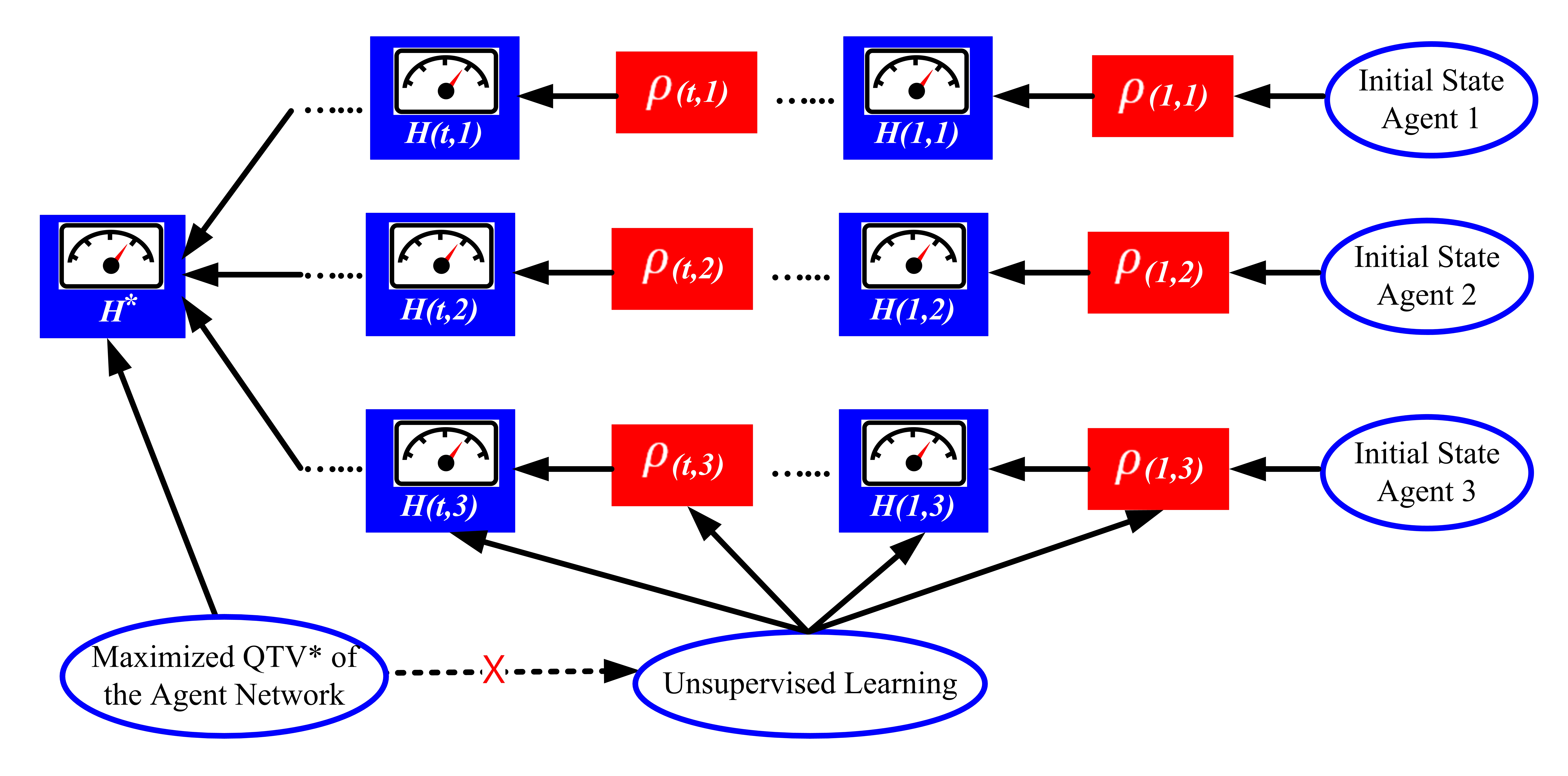}
         \caption{CSOAs in the QAET-QIG Framework.}   
    \label{fig:manybody}
    \end{minipage}
\end{figure}

In the classic quantum mechanics, a quantum evolution is modeled as a time-dependent process characterized by Hamiltonians in Schrodinger's equations. Collaborative and self-organizing behavior of CSOAs are modeled as an unsupervised learning or evolution process.
Equation~(\ref{Schrodinger}) is the time-dependent Schrödinger equation and evolution of a quantum state $\psi (\vec{x},t)$, 
\begin{equation}
    i\hbar{\frac {d}{dt}}\psi (\vec{x},t)=H(t)\psi (\vec{x},t).
\label{Schrodinger}
\end{equation}
Equation~(\ref{SchrodingerSolution}) shows the solution to Equation~(\ref{Schrodinger}):

\begin{equation}    
\label{SchrodingerSolution}
\psi(\vec{x},t)=e^{-iH(t)t/\hbar}\psi(\vec{x},0)
=U(t)\psi (\vec{x},0).
\end{equation}
The operator $U(t)=e^{-iH(t)t/\hbar }$
is the time-evolution operator and unitary. $H$ has to be Hermitian (i.e., $H^\dag=H$), so 
$
\langle \psi(\vec{x},t) \mid \psi(\vec{x},t) \rangle
=
\langle \psi(\vec{x},0) \mid \psi(\vec{x},0) \rangle
= 1.
$
The eigenstates of the Hamiltonian $H(t)$ are typical energy eigenstates in a physical system.
A quantum evolution can be viewed as an unsupervised learning system optimizes its value (e.g., energy or entropy) using natural mechanisms such as quantum adiabatic evolution transformation (QAET)~\cite{qae}. According to the adiabatic theory, a QAET refers to a slow, continuous change of the Hamiltonian, where if the change is sufficiently slow or adiabatic, the system remains in its instantaneous ground state throughout the evolution.  
In a traditional QAET setting, one assumes the beginning Hamiltonian is $H_B$ and ending $H_C$,  the objective is to optimize the final measurement of $\ket{\psi(T,\gamma,\beta)}$ at time $T$ by changing $\gamma=(\gamma_1,...,\gamma_p)$ and $\beta=(\beta_1,...,\beta_p)$ in Equation~(\ref{eq:QAET}), using hybrid classic and quantum computing to optimize parameters as shown in Equation~(\ref{eq:QAET}) and Fig.~\ref{fig:traditionalQAET}.  

\begin{equation}
\ket{\psi(T,\gamma,\beta)}=\prod_{t=1}^TU_B(\beta_t)U_C(\gamma_t)\ket{\psi(0)},
\label{eq:QAET}
\end{equation}
where
$U_C(\gamma_t)=e^{-i\gamma_tH_C},U_B(\beta_t)=e^{-i\beta_tH_B}$.
To compute $\gamma_t,\beta_t$, the QAET process slowly changes $H_B$ to $H_C$ by designing a trajectory  $s(t)$ to obtain the optimal energy state of $H_C$ using Equation~(\ref{adiabatic})~\cite{MIT2000}:

\begin{equation}
\label{adiabatic}
    H(t)=[1-s(t)]H_B+s(t)H_C,
\end{equation}
where $s(t)$ is a smooth function, $0\le s(t)\le 1$, $s(0)=0$ and $s(T)=1$.
A QAET can play an essential role to generate robust quantum states for quantum computing~\cite{robustness}.
We show that a measurement combined with a quantum intelligence game (QIG) forced by the environment can be an alternative method to the traditional QAET. 
When $G$ evolves to $H^*$, $H_B=G$ and $H_C=H^*$ as shown in Fig.~\ref{fig:manybody},  
In this paper, we study a team of CSOAs, each takes a constant measurement from its environment (e.g., mission demand and interactions with neighbors' state) while $G$ evolves and converges to $H^*.$

\subsection{Game Theory} 
Our goal is to apply the QAET-QIG framework to a wargame construct where agents  cooperate or compete.

In a classic or quantum game, a unilateral move means one player changes its strategy while the other players' strategies remain fixed. Nash equilibrium (NE)~\cite{qgstanford} characterizes a strategy $\psi^{*}_l$ no agent can make unilateral move to increase its utility without changing others' such that
\begin{equation}
u_l(\psi_l^{*},\psi_{-l}^{*})
\geq
u_l(\psi_l,\psi_{-l}^{*})
\label{eq:ne}
\end{equation}
for all $\psi_l$ and $l$. $(\psi_l, \psi_{-l})$ is the choice of player $l$ relative to all other players $-l$. $u$ is a utility or measurement function.

In a classical or quantum game, a unilateral move means
one player changes its strategy while the other players'
strategies remain fixed. Nash equilibrium (NE)~\cite{qgstanford}
characterizes a strategy profile $\boldsymbol{\psi}^{*}$
in which no agent can increase its utility through a
unilateral move while the other agents' strategies remain
unchanged, such that
\begin{equation}
u_l(\psi_l^{*},\psi_{-l}^{*})
\geq
u_l(\psi_l,\psi_{-l}^{*})
\label{eq:ne}
\end{equation}
for all feasible $\psi_l$ and all agents $l$.
Here, $(\psi_l,\psi_{-l})$ denotes the strategy profile
consisting of agent $l$'s strategy and the strategies
of all other agents, denoted by $-l$.
The function $u_l$ is the utility or expected
payoff function of agent $l$. \emph{A selfish move} is a unilateral move in which a
player changes its strategy to strictly increase its own
payoff, regardless of the effects on other players.
A sequence of selfish moves may converge to a Nash
equilibrium (NE), although the resulting equilibrium
may be suboptimal for the system as a whole.
In this paper, we demonstrate that global system performance optimization
can emerge from certain sequences of unilateral
selfish moves.


\subsubsection{Potential Game Theory:}
Potential game theory provides a mathematical framework for analyzing decentralized multi-agent
systems in which agents independently select actions to improve their local utilities.
Monderer and Shapley introduced potential games as a class of games in which unilateral changes in individual utility are related to changes in a common scalar potential function~\cite{MondererShapley1996}.

\section{Link to Knowledge Graphs}
A team of CSOAs carry out a task.  The environment, which measures and constrains the effects of CSOAs' actions and workload,is modeled as the time-dependent Hamiltonian. 
Meanwhile, the environmental $H$ graph is a directed graph, e.g., an asymmetric, non-negative real, causal graph.  In this case, $H$ might be non-Hermitian, however, $M_H=H^{\dagger}H=H^{T}H$ is a Hermitian matrix. 
Each agent has only a local knowledge, e.g., a peer list of other agents it can connect to.  

\begin{figure}[htbp]
\centering   
\includegraphics[width=0.85\textwidth]{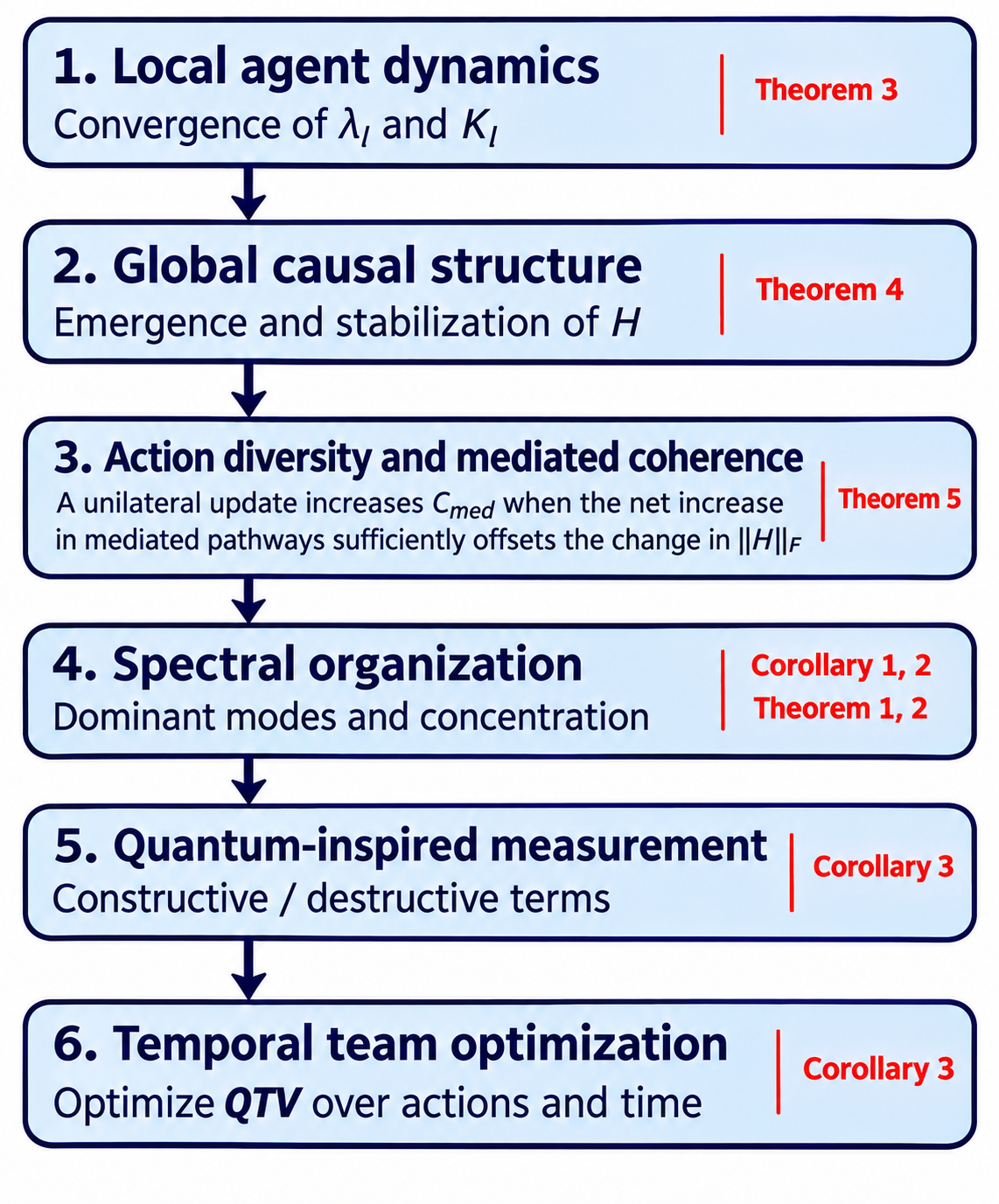}
\caption{The QAET--QIG framework for CSOAs}   \label{fig:qaet_qig}
\end{figure}

The contributions of this paper are summarized as follows:
\begin{enumerate}
\item We show that a multi-agent quantum system converges to an equilibrium state which has a high measurement due to the causal coherence via a QAET-QIG evolution in a superpositioned torus. The measurement or quantum theoretic
value (QTV) of the system is optimized when a measurement operator has a causal structure of high mediation strength. 
\item We demonstrate the QAET-QIG framework in Fig.~\ref{fig:manybody} and show \emph{several theorems} and \emph{one algorithm} used to compute QTV, and compare them with the traditional QAET as shown in Fig.~\ref{fig:traditionalQAET}. 
\item We apply the QAET-QIG framework to a wargame construct that can potentially improve
traditional cooperation processes, measured
in the values of distributed participation, load balancing, and signature
reduction, with mixed agents of
ships and ports in a contested environment. Fig.~\ref{fig:qaet_qig} shows the QAET--QIG framework and steps for CSOAs applied to the use case that is discussed in this paper. Corollaries 1 and 2, and Theorem 1 and 2 are previous theories. They are instantiated by Theorem 3, 4, 5, and Corollary 3, which are customized to the use case.
\end{enumerate}

\section{Torus Corollaries}
We present two corollaries, detailed proofs and examples can be found in ~\cite{2-body,stockApplication}.

\begin{corollary}
[Quantum Theoretic Value or QTV, QAET-QIG Mechanism]
A multi-agent system, with a $M_H(t)=H(t)^TH(t)$ as an environment measurement at time $t$, converges to an equilibrium state via a QAET-QIG process shown in Fig.~\ref{fig:manybody}.
$QTV (t)$ is the quantum theoretic value of a quantum superposition system in Equation~(\ref{eq:superp}) or Equation~(\ref{eq:multiagent}) at $t$: 
\begin{equation}
QTV(t)=\bra{\psi(t)}M_H(t)\ket{\psi(t)}.
\label{eq:QTV}
\end{equation}
Assume $M_H(t)$'s eigenvalues are ordered, i.e.,
$\sigma^2_{max}(t)=\sigma^2_{1}(t) \ge...\ge \sigma^2_{L}(t)\ge 0$. 
\begin{align}
QTV(t)
&\le \sigma_{max}^2(t).
\label{eq:measurementP}
\end{align}

The $QTV^*$ of a quantum system is the equilibrium measurement or value in Equation~(\ref{eq:QTV}) when $t \rightarrow \infty$,  $H(t) \rightarrow H^*$, and $M_H(t)\rightarrow M_H^*$.
\end{corollary}
Equation~(\ref{eq:measurementP}) shows $QTV(t)$ is a weighted sum of eigenvalues of  $M_H(t)$ and the weights 
$\vec{\lambda}(t)=\begin{bmatrix}
   \lambda_1(t) \\  
    ...\\   
   \lambda_L(t) 
\end{bmatrix}$ 
are the probability amplitudes of the quantum state $\ket{\psi(t)}$ measured at $M_H(t)$ since
\begin{align}
QTV(t)&=\bra{\psi(t)}M_H(t)\ket{\psi(t)} \notag \\
&=\bra{\psi(t)}(V(t))^\dagger \boldsymbol{\sigma}^2(t) V(t)\ket{\psi(t)}\notag \\
&=\sum_{l=1}^{L}\sigma^2_{l}
(t)\braket{\psi'_l(t)|\psi'_l(t)} \notag \\
&=\sum_{l=1}^{L}\sigma^2_{l}
(t)\lambda_{l}(t) \notag \\
&\le \sigma_{max}^2(t)
\label{eq:measurementP}
\end{align}

We compute a normalized QTV in Equation~(\ref{eq:QTVnormalized}):
\begin{equation}
Normalized\ QTV(t)=\frac{\bra{\psi(t)}M_H(t)\ket{\psi(t)}}{\operatorname{Tr}(M_H(t))} \le 1
\label{eq:QTVnormalized}.
\end{equation}
For a directed nonnegative real $H$, for example, a causal graph, since $M_H=H^TH$, $\sigma_{max}$ is the spectral norm of $H$, which gives the maximal one-step amplification of a unit input wave function.
In a causal network represented by a directed graph $H$, this corresponds to the \emph{strongest possible coupling intensity} achievable in a single propagation step.
Large $\sigma_{max}$ indicates the highest coherent and strongest connected
dominant direction of the distributed participation.

\begin{corollary}  
For any quantum state that is a superposition of two orthonormal energy eigenstates $\psi_1$ and $\psi_2$, or pure states in 
$ \mathcal{H}_A \otimes \mathcal{H}_B$ with distinct eigenvalues $E_1, E_2$,
\begin{equation}  
\psi(t) = \lambda_1 \, e^{-i E_1 t} \psi_1 + \lambda_2 \, e^{-i E_2 t} \psi_2,
\label{eq:superp2}
\end{equation}
where $\lambda_1^2+\lambda_2^2=1$, the time-evolved state traces a torus \( \mathbb{T}^2 \subset {Hilbert\ Space} \). The QTV of $\psi$ is the measurement value against $M_H$. QTV is time-dependent on the torus and optimized by leveraging quantum coherence, assume that $\psi_1$ and $\psi_2$ are 
pure states $\phi_1,\chi_1$ from $\mathcal{H}_A$ and $\phi_2,\chi_2$ from $\mathcal{H}_B$ as follows:
\begin{equation}
|\psi_1\rangle = |\phi_1\rangle \otimes |\chi_1\rangle,\quad
|\psi_2\rangle = |\phi_2\rangle \otimes |\chi_2\rangle
\label{nonentangledtorus}
\end{equation}
\begin{align}
QTV_{torus}(t)
& \le \text{spectral norm squared ($H$)} \notag \\
&=\text{max eigenvalue ($M_H$)}.
\end{align}
This result can generalize a superposition of \( L \) orthogonal eigenstates with distinct energies \( \{E_1, E_2, \dots, E_{L}\} \), the system evolves on an \( L \)-dimensional torus:
\begin{equation}
\mathbb{T}^L = S^1 \times S^1 \times \cdots \times S^1.
\end{equation}
\label{theorem:torus}
\end{corollary}
\vspace{-0.3 in}
The best-performance torus emerges from coherent
superposition when the coefficients $\lambda_1$
and $\lambda_2$ attain a configuration that optimally
aligns with the measurement
matrix. Each distinct energy eigenvalue \( E_k \) induces a phase evolution \( e^{-i E_k t} \), corresponding to a rotation on a manifold \( S^1 \) (i.e., a unit circle). The phase evolution $e^{-iE_k t}$
remains fixed and is not itself optimized.
Thus, the emergence of the best-performance torus
is governed by the optimization of the superposition
coefficients relative to the measurement operator,
rather than by changes in the phase dynamics.

To maximize $QTV(t)$, the system seeks an optimal
combination $(t^*,\vec{\lambda}^*)$ such that the
resulting superposition state
$|\psi(t^*,\vec{\lambda}^*)\rangle$
aligns with the dominant eigenspace of the
measurement matrix $M_H$. Such alignment maximizes
the expected measurement value, while its persistence
under temporal evolution determines the stability
of the optimal configuration.

\section{Formalization of Mediated Coherence}
\begin{figure}[H]
    \centering        \includegraphics[scale=0.40]{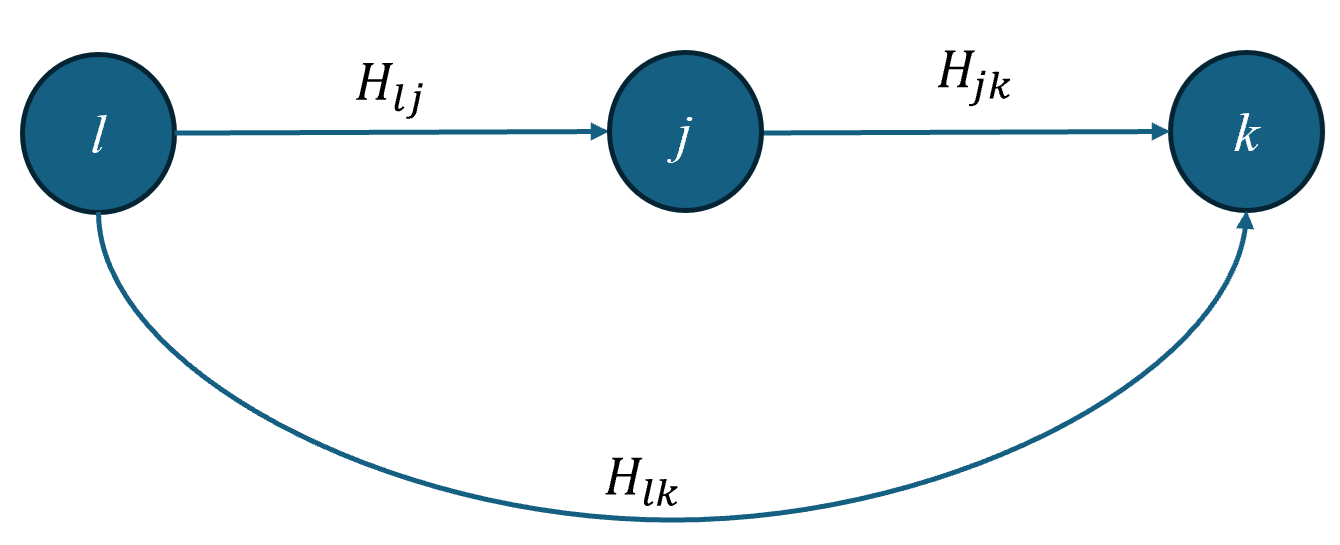}
    \caption{Causal Mediation Ratio}
    \label{fig:cmedratio}
\end{figure}

\textbf{Definition Causal Adjacency Matrix:} Let $H \in \mathbb{R}^{L \times L}$ be the adjacency matrix of a directed graph of causal or sequential links. The total connectivity energy is given by the Frobenius norm squared of $H$, which is the trace of $M_H$:
\begin{equation}
\|H\|_F^2 =  \text{Tr}(M_H)= \text{Tr}(H^T H) = \sigma^2
\end{equation}\\
\textbf{Definition Mediation Ratio:} We define the Mediation Ratio ($C_{med}$) as the normalized differential between second-order path integration  and direct path in Equation~(\ref{eq:cmed}):
\begin{equation}
C_{med} = \frac{\sum_{l,k} (\sum_j H_{lj}H_{jk} - H_{lk}^2)}{\|H\|_F^2}
\label{eq:cmed}
\end{equation}
Fig.~\ref{fig:cmedratio} shows the relations of nodes to define $C_{med}$.
\vspace{-0.3 in}
$C_{med}$ is related to the concept of \emph{three-path curl} which extends the
mathematical notion of curvature from continuous manifolds to discrete
directed systems. 
 In classical differential geometry, curvature arises
from the noncommutativity of parallel transport
\cite{kobayashi1963foundations,flanders1963differential}.
In quantum mechanics, Berry curvature captures
the phase memory accumulated by a wave function under cyclic parameter
transport \cite{berry1984phase}.  
In the domain of information geometry, curvature of the Fisher--Rao
manifold quantifies the path dependence of statistical learning
\cite{amari2016information}.
 Stochastic and directed networks use Ricci-like curvature measures
\cite{ollivier2009ricci,ni2018directed,crane2020curvature}.
These frameworks consistently interpret curvature as a measure of
\emph{path-dependence, feedback, and structural memory}.  


\begin{theorem}[Structural Rank-1 Emergence via Mediation] For a directed graph $H$, 
\begin{align}
\|H\|_F^2= \operatorname{Tr}(H^T H)
=\sigma_1^2 + \dots + \sigma_L^2
= \sigma)^2
\label{eq:traceF}
\end{align}
where $\sigma_{max} = \sigma_1 \ge\dots\ge \sigma_L$ are the singular values of $H$. The normalized spectral norm of $H$ can be written as follows:
\begin{equation}
\text{Normalized spectral norm of } H=\frac{\sigma_{max}}{\sqrt{\operatorname{Tr}(H^TH)}} \ge \text{Normalized QTV of H}
\end{equation}
Increasing $C_{\mathrm{med}}$ raises the lower bound on the
fraction of the total Frobenius energy carried by the dominant
singular mode.  
If, additionally,
\begin{equation}
\frac{C_{\mathrm{med}}+1}{L}\rightarrow1,
\label{cmeds}
\end{equation}
then
\begin{equation}
\frac{\sigma_{\max}^2(t)}{\|H(t)\|_F^2}\rightarrow1.
\label{ratios}
\end{equation}
$H$ approaches a rank-1
direction.

\label{theorem:cmed2rank1}
\end{theorem}
\begin{proof}
For any directed real graph, the spectral norm $\|H\|_2$ or the maximum singular value of $H$ has the following relations: 
\begin{equation}
\|H\|_2 \geq \sqrt{\|H^2\|_2}
\label{eq:banachH}
\end{equation}
The inequality $\|AB\|_2 \le \|A\|_2 \|B\|_2$ is known as the submultiplicative property of Banach Algebras~\cite{submulti}. Here, $A=B=H$ in Equation~(\ref{eq:banachH}).

\begin{align}
\sum_{l,k}\left(\sum_j H_{lj}H_{jk}-H_{lk}^2\right) 
=
\sum_{l,k}(H^2)_{lk}
-
\sum_{l,k}H_{lk}^2
=
\vec{1}^T H^2 \vec{1}
-
\|H\|_F^2 .
\end{align}

Therefore,
\begin{align}
\frac{\sigma_{max}^2}{\sum_{l=1}^L \sigma_l^2} 
&\ge
\frac{C_{med}+1}{L},
\label{eq:lowerbound}
\end{align}
where $L$ is the number of nodes in a directed real graph.
Equation~(\ref{eq:lowerbound}) gives
\begin{equation}
1
\geq
\frac{\sigma_{max}^2(t)}
{\|H(t)\|_F^2}
\geq
\frac{C_{\mathrm{med}}(H(t))+1}{L}
\label{eq:qtvcmed}
\end{equation}
Increasing $C_{\mathrm{med}}$ raises the lower bound on the
fraction of the total Frobenius energy carried by the dominant
When $\frac{C_{med}+1}{L} \rightarrow1$ then $\frac{\sigma_{max}^2}{\sum_{l=1}^L \sigma_l^2}  \rightarrow1$, consequently, $H$ approaches the
rank-1 matrix set in relative Frobenius norm.
\end{proof}

\begin{theorem}[Optimal Torus Radii]
Let $G|\psi_l\rangle=E_l|\psi_l\rangle$
and $M_H=H^T H$.
Consider the radii
$\vec{\lambda}=[\lambda_1,\dots,\lambda_L]^T$
subject to $\lambda_l\geq0$ and
$\sum_{l=1}^{L}\lambda_l^2=1$,
as defined in Equations~(\ref{eq:superp})
and~(\ref{eq:multiagent}).
The measurement functional
$QTV(\vec{\lambda},t)$, defined in
Equation~(\ref{eq:QTV}), is a function
of $\vec{\lambda}$ and $t$.
The maximum achievable QTV can be determined
by sequentially optimizing $t$ and
$\vec{\lambda}$:
\begin{equation}
QTV_{\max}(\vec{\lambda})
:=
\sup_{t\in\mathbb{R}}
QTV(\vec{\lambda},t).
\end{equation}
If the energy eigenvalues
$\{E_l\}_{l=1}^{L}$ are rationally
independent, then, by Kronecker's density
theorem, the phase trajectory
\[
\left(
e^{-iE_1t},\ldots,
e^{-iE_Lt}
\right)
\]
is dense in the full $L$-dimensional
torus $\mathbb{T}^{L}$.
Consequently,
\begin{equation}
\max_{\substack{\vec{\lambda}\geq0\\
\|\vec{\lambda}\|_2=1}}
QTV_{\max}(\vec{\lambda})
=
\mu_{\max}(M_H)
=
\|H\|_2^2,
\end{equation}
and an optimal choice of radii is
\begin{equation}
\lambda_l^\star
=
|(u_{\max}(M_H))_l|,
\end{equation}
where $u_{\max}(M_H)$ is a normalized
eigenvector of $M_H$ associated with
its largest eigenvalue.
\label{thm:qtvevolves}
\end{theorem}
\begin{proof}
Expanding the measurement functional gives
\begin{equation}
QTV(\vec{\lambda},t)
=
\sum_{l=1}^{L}
\lambda_l^2(M_H)_{ll}
+
2\sum_{l<j}
\lambda_l\lambda_j
\Re\left(
(M_H)_{lj}
e^{-i(E_j-E_l)t}
\right).
\label{eq:qtvt}
\end{equation}
If the energy eigenvalues
$\{E_l\}_{l=1}^{L}$ are rationally
independent, then, by Kronecker's
density theorem
\cite{walters1982ergodic,teschl2012ode},
the phase trajectory is dense in
$\mathbb{T}^{L}$.
Consequently, for any fixed admissible
$\vec{\lambda}$, the supremum of $QTV$
over time equals its maximum over all
phase configurations on the torus.
Optimizing the radii
$\vec{\lambda}\geq0$ subject to
$\|\vec{\lambda}\|_2=1$ allows the
superposition state to approximate
any normalized complex vector.
By the Rayleigh--Ritz variational
principle,
\begin{equation}
\sup_{\substack{t\in\mathbb{R},\,
\vec{\lambda}\geq0\\
\|\vec{\lambda}\|_2=1}}
QTV(\vec{\lambda},t)
=
\mu_{\max}(M_H)
=
\|H\|_2^2.
\label{eq:kronecker}
\end{equation}
The optimal radii are given by the magnitudes of the components of a normalized dominant eigenvector
of $M_H$.
\end{proof}

When agents are associated with distinct
frequencies $\omega_l=E_l$, maximizing
$QTV$ can be interpreted as achieving an
optimal collective phase alignment.
The optimal radii determine the relative
amplitudes of agent contributions, while
the prescribed frequency evolution determines
their relative phases.
If the relative frequencies are rationally
independent, the theorem
guarantees that the phase trajectory approaches
any desired configuration on the relative-phase
torus arbitrarily closely.
Consequently, the agents can attain arbitrarily
close approximations to the phase synchronization
pattern associated with the dominant eigenspace
of $M_H$, thereby approaching the maximum
achievable quantum theoretical value.

\section{Updating $H(t)$ Based on Unilateral Self-Organizing}

\begin{algorithm}[H]
\caption{Time-Indexed Unilateral Causal Self-Organizing}
\label{alg:time_indexed_causal_reinforcement}
\begin{algorithmic}[1]
\REQUIRE A directed graph $H(0)\in\mathbb{R}^{L\times L}$, 

\FOR{$t=0,1,\ldots,T$}
    \STATE Generate a unilateral update for each agent $l$ locally:


\begin{equation}
\lambda_l(t)
=
\lambda_l^{D}(t)
+
\lambda_l^{JAR}(t),
\label{unilateral}
\end{equation}
  
    \STATE Compute current normalized mediation based on the definitions in Equation~(\ref{eq:cmed}):
    \STATE Compute normalized spectral norm squared or 
    $QTV(t)
    = \frac{\sigma^2_{max}}{Trace(M_H(t))}$ 
    of H(t):
    \[         H(t)^TH(t)\vec{\lambda}_{max}=\sigma^2_{max}\vec{\lambda}_{max}
    \]
    \STATE Compute the entropy $Entropy(t)$ of $\vec{\lambda}_{max}$  
    \RETURN $H(t)$, $\frac{C_{\mathrm{med}+1} }{L}$(normalized $C_{med}$), $QTV(t)$, and $Entropy(t)$ for plots
\ENDFOR
\end{algorithmic}
\end{algorithm}

\section{Use Case: Kill Webs for a Wargame Construct}
As a use case, we start with the following commander intent of a designed scenario:

"Our scenario is set in a future war at sea conflict where U.S. land forces are stationed in various places in the Philippines 
and must be resupplied. An adversary threatens the sea lift logistic lines into the Philippines with antiship ballistic 
missiles; antiship missiles launched from long-range aircraft, submarines, and surface combatants; and torpedo-firing 
submarines. U.S. Navy ships are needed to protect approaches to strategically located ports of San Diego, Pearl 
Harbor, Guam, Davao, and Yokosuka from ballistic missile attack, mines, and submarines. U.S. Navy ships also are 
needed to provide protection to logistics and amphibious lift ships as they make their way across the Philippine Sea. 
Other ships are tasked as “hunters” to find and destroy enemy surface ships and submarines, or collect critical 
information needed to defeat the enemy. 
The Navy Mission Planner will assist in assigning ships to missions in a two-week tactical scenario as well as provide 
logistic support schedules. In this scenario, we have received requirements for all the missions noted earlier, and 
especially to support a convoy of amphibious lift ships during their transit from Guam to Davao, Philippines. Prerequisite 
missions are identified for a port break out of Guam. For example, a mine warfare (MIW) mission is required a day 
before the amphibious ships leave port to ensure no mines exist along the exiting channel. An integrated air mission defense (IAMD) mission and anti-submarine warfare (ASW)
mission are required outside the port the day of the transit to protect the ships as they depart. An ESCORT mission is 
needed to protect the group all along its intended track. Likewise, for a “port break in,” MIW is needed a day before the 
group arrives in the Philippines and IAMD and ASW missions mirrored for protection at the terminal port. Constraints 
to fill these missions include a limited number of combatants available, the need for the missions to be logistically 
supportable, and the time and distance required of the ships to transit to meet the missions. We begin our tactical 
scenario mid-war, where ships are already employed to various regions and missions with varying degrees of on-board 
fuel, stores, and ammunition."~\cite{kline}

We apply the QAET-QIG framework to this scenario with an assumption of a contested logistics, indicating that agent to agent communication may not be available all the time and each agent can only communicate with nearby  agents based on the distances.  We want to optimize the blue agents' collaboration by measuring the overall effectiveness after each agent makes a locally informed unilateral move of independent decisions using locally available information. 

The notation used in the model is summarized as follows:

\begin{itemize}
    \item \(\lambda_l^D(t)\): How well can agent \(l\) satisfy the mission demand at time \(t\)?

    \item \(A\): \(18\times18\) action-dependence matrix. How does an agent's previous action affect what it can or should do next?

    \item \(R\): \(18\times18\) action-relation matrix. How should an agent's action relate to the actions of neighboring agents?

    \item \(J\): Dynamic \(29\times29\) geographic agent--agent coupling matrix. How strongly does geographic proximity couple the agents?

    \item \(H\): Evolving \(29\times29\) global agent interaction matrix.

    \item \(a_l\) and \(a_j\): Current actions of agents \(l\) and \(j\), respectively, which provide the mapping from the 18-action space into the 29-agent space.
\end{itemize}

Table~\ref{demand} shows the global mission demand by scenario day. Table~\ref{actions} defines the 18 actions of each agent can take. 
Table~\ref{agents} shows agent definitions, initial locations, and capabilities. Each agent has a randomly assigned availability state to indicate if  there is loss of a combatant or closure of a port. The initial action of an agent is set to be standby. 
Table~\ref{fig:killmatrix} defines the action relations $A$, where "1" represents a feasible transition between two tasks/actions. 
The $A$ matrix is kept in the same form that zeros and positive numbers are in the same locations during the evolution, only weights change.

\begin{table}[htbp]
\centering
\caption{Global Mission Demand by Scenario Day}
\label{tab:global_demand}
\small
\begin{tabular}{c c l l p{6.0cm}}
\hline
\textbf{Day Start} & \textbf{Day End} &
\textbf{Task Location} & \textbf{Required Action} & \textbf{Notes} \\
\hline
1  & 1  & Guam approaches
   & MIW
   & Mine warfare, one day before convoy departure \\

2  & 2  & Guam approaches
   & IAMD
   & Integrated air mission defense, protect port breakout on departure day \\

2  & 2  & Guam approaches
   & ASW
   & Anti-submarine warfare, protect port breakout on departure day \\

2  & 12 & Guam $\rightarrow$ Davao route
   & ESCORT
   & Continuous convoy protection \\

2  & 12 & Philippine Sea
   & ISR
   & Threat detection \& targeting information \\

13 & 13 & Davao approaches
   & MIW
   & One day before convoy arrival \\

14 & 14 & Davao approaches
   & IAMD + ASW
   & Protect port break-in \\
\hline
\end{tabular}
\label{demand}
\end{table}

\begin{table}[htbp]
\centering
\caption{Task/Action Definitions}
\label{tab:action_definitions}
\small
\begin{tabular}{c l p{9.0cm}}
\hline
\textbf{Action ID} & \textbf{Action Name} & \textbf{Description} \\
\hline
1  & MIW              & Mine warfare / channel clearance \\
2  & IAMD             & Integrated air and missile defense \\
3  & ASW              & Anti-submarine warfare \\
4  & ESCORT           & Continuous protection of lift/logistics ships \\
5  & Hunt Surface   & Find and defeat hostile surface combatants \\
6  & Hunt Sub        & Find and defeat hostile submarines \\
7  & ISR              & Collect intelligence, surveillance, and reconnaissance \\
8  & Convoy Lift    & Move protected logistics cargo \\
9  & Amphib Lift    & Move amphibious forces and equipment \\
10 & Refuel           & Provide or receive fuel support \\
11 & Rearm            & Provide or receive ammunition support \\
12 & Resupply        & Provide or receive stores and cargo \\
13 & Port Breakout   & Secure departure from a port \\
14 & Port Breakin    & Secure arrival into a port \\
15 & Transit          & Move between assigned locations \\
16 & Port Protection & Defend port approaches \\
17 & Logistics Support     & Schedule and coordinate logistics \\
18 & Standby          & Remain ready for reassignment \\
\hline
\end{tabular}
\label{actions}
\end{table}

\begin{table}[htbp]
\centering
\caption{Agent Definitions, Locations, and Capabilities}
\label{tab:agents}

\makebox[\textwidth][c]{%
\resizebox{1.3\textwidth}{!}{%
\begin{tabular}{c l l r r l l r l}
\hline
\textbf{ID} &
\textbf{Agent Name} &
\textbf{Type} &
\textbf{Latitude} &
\textbf{Longitude} &
\textbf{Capabilities} &
\textbf{Start Region} &
\textbf{Speed (knots)} &
\textbf{Mission} \\
\hline

1  & CG61 Monterey         & Ship & 32.5000 & -117.5000 & 2,3,4,5,7,15,16,18    & r1                 & 24.0 & \\
2  & CG65 Chosin           & Ship & 13.5050 & 144.5000  & 2,3,4,5,7,15,16,18    & r4                 & 24.0 & \\
3  & CG66 Hue City         & Ship & 19.0000 & -155.2500 & 2,3,4,5,7,15,16,18    & r2                 & 24.0 & \\
4  & CG72 Vella Gulf       & Ship & 32.2050 & 135.5000  & 2,3,4,5,7,15,16,18    & r12                & 24.0 & \\
5  & DDG90 Chung-Hoon      & Ship & 13.4480 & 144.6560  & 2,3,4,5,6,7,15,16,18  & Guam               & 24.0 & \\
6  & DDG92 Momsen          & Ship & 13.4440 & 144.6620  & 2,3,4,5,6,7,15,16,18  & Guam               & 24.0 & \\
7  & DDG100 Kidd           & Ship & 32.6890 & -117.2460 & 2,3,4,5,6,7,15,16,18  & San Diego          & 24.0 & \\
8  & DDG111 Spruance       & Ship & 35.2930 & 139.6720  & 2,3,4,5,6,7,15,16,18  & Yokosuka           & 24.0 & \\
9  & DDG112 Michael Murphy & Ship & 13.4400 & 144.6500  & 2,3,4,5,6,7,15,16,18  & Guam               & 24.0 & \\
10 & LCS8 Montgomery       & Ship & 6.0040  & 126.5000  & 1,3,4,6,7,13,15,16,18 & r8                 & 24.0 & \\
11 & LCS11 Sioux City      & Ship & 32.1950 & 135.5050  & 1,3,4,6,7,13,15,16,18 & r12                & 15.0 & \\
12 & LCS20 Cincinnati      & Ship & 5.9960  & 126.5050  & 1,3,4,6,7,13,15,16,18 & r8                 & 15.0 & \\
13 & SSN722 Key West       & Ship & 18.6000 & 125.1000  & 3,5,6,7,15,18         & r11                & 24.0 & \\
14 & SSN754 Topeka         & Ship & 24.0000 & 129.2000  & 3,5,6,7,15,18         & r9                 & 24.0 & \\
15 & MCM8 Pioneer          & Ship & 13.4950 & 144.4950  & 1,3,4,6,7,13,15,16,18 & r4                 & 24.0 & \\
16 & MCM10 Warrior         & Ship & 13.5000 & 144.5080  & 1,3,4,6,7,13,15,16,18 & r4                 & 24.0 & \\
17 & LHD1 Wasp             & Ship & 13.4500 & 144.6480  & 4,8,9,12,13,14,15,18  & Guam               & 24.0 & \\
18 & LPD20 Green Bay       & Ship & 13.4380 & 144.6600  & 4,8,9,12,13,14,15,18  & Guam               & 15.0 & \\
19 & LSD42 Germantown      & Ship & 13.4520 & 144.6680  & 4,8,9,12,13,14,15,18  & Guam               & 15.0 & \\
20 & LSD48 Ashland         & Ship & 6.0000  & 126.4920  & 4,8,9,12,13,14,15,18  & r8                 & 15.0 & \\
21 & TAO195 Leroy Grumman  & Ship & 10.0000 & 135.0000  & 10,12,15,17,18        & r6                 & 24.0 & \\
22 & TAO196 Kanawha        & Ship & 32.5080 & -117.4920 & 10,12,15,17,18        & r1                 & 24.0 & \\
23 & TAO197 Pecos          & Ship & 19.0080 & -155.2420 & 10,12,15,17,18        & r2                 & 24.0 & \\
24 & TAO199 Tippecanoe     & Ship & 32.2000 & 135.4900  & 10,12,15,17,18        & r12                & 24.0 & \\
\hline
25 & San Diego             & Port & 32.6850 & -117.2460 & 10,11,12,14,16,17,18  & San Diego          & 0.0 & in-port replenishment (INREP)  \\
26 & Pearl Harbor          & Port & 21.3490 & -157.9750 & 10,11,12,14,16,17,18  & Pearl Harbor       & 0.0 & INREP \\
27 & Yokosuka              & Port & 35.2900 & 139.6720  & 10,11,12,14,16,17,18  & Yokosuka           & 0.0 & INREP \\
28 & Guam (Apra Harbor)    & Port & 13.4440 & 144.6560  & 10,11,12,14,16,17,18  & Guam (Apra Harbor) & 0.0 & INREP\\
29 & Davao (Sasa)          & Port & 7.1282  & 125.6637  & 10,11,12,14,16,17,18  & Davao (Sasa)       & 0.0 & INREP \\
\hline
\end{tabular}%
}}
\label{agents}
\end{table}

\begin{table}[htbp]
\centering
\caption{Sequential Action Dependence Matrix $A$}
\label{tab:action_dependence}

\resizebox{1.25\textwidth}{!}{%
\begin{tabular}{l|rrrrrrrrrrrrrrrrrr}
\hline
\textbf{Tasks/Actions}
& \textbf{MIW}
& \textbf{IAMD}
& \textbf{ASW}
& \textbf{ESCORT}
& \textbf{Hunt Surface}
& \textbf{Hunt Sub}
& \textbf{ISR}
& \textbf{Convoy Lift}
& \textbf{Amphib Lift}
& \textbf{Refuel}
& \textbf{Rearm}
& \textbf{Resupply}
& \textbf{Port Breakout}
& \textbf{Port Breakin}
& \textbf{Transit}
& \textbf{Port Protection}
& \textbf{Log Support}
& \textbf{Standby} \\
\hline
MIW
&0&0&0&1&0&0&0&1&1&0&0&0&1&1&1&1&0&0\\
IAMD
&0&0&0&1&0&0&0&1&1&0&0&0&1&1&1&1&0&0\\
ASW
&0&0&0&1&0&1&0&1&1&0&0&0&1&1&1&1&0&0\\
ESCORT
&0&0&0&0&1&1&0&1&1&0&0&0&0&0&1&0&0&0\\
Hunt Surface
&0&0&0&1&0&0&0&1&1&0&0&0&0&0&1&0&0&0\\
Hunt Sub
&0&0&1&1&0&0&0&1&1&0&0&0&0&0&1&0&0&0\\
ISR
&1&1&1&1&1&1&0&0&0&0&0&0&1&1&1&1&0&0\\
Convoy Lift
&0&0&0&0&0&0&0&0&0&0&0&1&0&1&1&0&1&0\\
Amphib Lift
&0&0&0&0&0&0&0&0&0&0&0&1&0&1&1&0&1&0\\
Refuel
&0&0&0&1&1&1&1&1&1&0&0&0&0&0&1&0&1&0\\
Rearm
&0&1&1&1&1&1&0&0&0&0&0&0&0&0&0&1&0&0\\
Resupply
&0&0&0&0&0&0&0&1&1&1&1&0&0&1&1&1&1&0\\
Port Breakout
&0&0&0&1&0&0&0&1&1&0&0&0&0&0&1&0&0&0\\
Port Breakin
&0&0&0&0&0&0&0&0&0&1&1&1&0&0&1&1&1&0\\
Transit
&1&1&1&1&0&0&1&0&0&1&1&1&1&1&0&0&1&0\\
Port Protection
&0&0&0&1&0&0&0&1&1&0&0&0&1&1&1&0&0&0\\
Log Support
&0&0&0&0&0&0&0&1&1&1&1&1&0&0&1&1&0&0\\
Standby
&1&1&1&1&1&1&1&1&1&1&1&1&1&1&1&1&1&1\\
\hline
\end{tabular}%
}
\label{fig:killmatrix}
\end{table}
$A \in \mathbb{R}^{18 \times 18}$ encodes a directional dependency structure among  tasks/actions extracted on the scenario.
With a quantum configuration, we model the overall effectiveness of the team is a wave function of a measurement of the superposition of each individual agent in Equation~(\ref{eq:superBlue}) and measured as the Normalized $QTV$ in Equation~(\ref{eq:QTVnormalized}), $L=29$:

\begin{equation}
|\psi_{\text{team}}(t)\rangle = \sum_{l=1}^{29} \lambda_l(t) e^{-iE_l t} |Agent\ l\rangle
\label{eq:superBlue2}
\end{equation}

\subsection{Local Measurement and Update}

For an agent \(l\), a measurement score is evaluated at time \(t\), the total payoff or utility for candidate action \(a\) is then

\begin{equation}
\lambda_l(a,t)
=
\lambda_l^D(a,t)
+
\lambda_l^{JAR}(a,t).
\label{unilateral}
\end{equation}
where \(\lambda_l^{D}(t)\) represents the local agent demand match, while
\(\lambda_l^{JAR}(t)\) represents the coherence of agent \(l\)
with other agents. $J$ and $R$ evolve in the sense that they are determined by agent \(l\)'s current action and its interactions with its neighbors. $A$ is a fixed action-action interaction. $ J\in\mathbb{R}^{29\times29}
$
is indexed by agents.
$A,R\in\mathbb{R}^{18\times18}$
are indexed by actions. If agent \(l\) considers action \(a\), and agent \(j\) currently performs \(a_j(t)\), 
the interaction payoff for agent \(l\) considering candidate action \(a\) at
time \(t\) is defined as $K=18,L=29$:

\begin{equation}
\lambda_l^{JAR}(a,t)
=
\left[
\sum_{k=1}^{K}
A(a_k,a)\,
\lambda_l(a_k,t-1)
\right]
\left[
\frac{
\displaystyle\sum_{j\in N_l}
J_{lj}(t)\,
R\!\left(a,a_j(t)\right)
}{L-1}
\right],
\label{eq:agentJAR}
\end{equation}
where 
\[
\mathcal N_l
=
\{j\ne l:J_{lj}\ne0\}.
\]
The first factor,
\[
\sum_{k=1}^{K}
A(a_k,a)\,
\lambda_l(a_k,t-1),
\]
represents the temporal payoff propagated from the previous action-payoff
state of agent \(l\) to candidate action \(a\). Here,
\(\lambda_l(a_k,t-1)\) is the payoff associated with action \(a_k\) for
agent \(l\) at the previous iteration, and \(A(a_k,a)\) represents the
dependence or transition from previous action \(a_k\) to candidate action
\(a\).
The second factor,
\[
\frac{1}{L-1}
\sum_{j\in N_l}
J_{lj}(t)\,
R\!\left(a,a_j(t)\right),
\]
represents the current interaction of candidate action \(a\) with the
actions of all other agents, weighted by the agent--agent coupling
\(J_{lj}(t)\).
Each row of \(A\) remains normalized so that
\begin{equation} 
\sum_a A(a_k,a)=1.
\label{eq:Anorm}
\end{equation}
The 40 iterations mean no physical movement during optimization; movement/fuel occurs once after the final iteration for the 24-hour day.
The 40 iterations are optimization/evolution iterations within tactical day \(d\). 
During iterations \(t=1,\ldots,40\) of a tactical day:
\[
\mathbf{x}_l^{(t)}=\mathbf{x}_l^{\text{day start}},
\]so \(J_{lj}\), insofar as it depends on geographic position, uses the same day-start locations throughout those 40 iterations. The agents evolve their action/payoff states,
\[
\boldsymbol{\lambda}_l^{(t-1)}
\rightarrow
\boldsymbol{\lambda}_l^{(t)},
\]and at iteration 40 we obtain the day's final action:
\[
a_l^{*}(d)=a_l^{(40)}.
\]Only after iteration 40 should physical evolution occur. Each ship then moves for the next 24 hours according to its final selected action and operational destination. 
For iterations \(t=1,\ldots,39\):
\[
\mathbf{x}_l(d,t)=
\operatorname{Move}\left(
\mathbf{x}_l(d,0),a_l(d,t),24\ {\rm hr}
\right).
\]
With the current fuel calibration,
\[
G_l(d)
=
D_l(d)\times 60\ {\rm gal/nmi}.
\]

\section{Convergence of Coupled Action-Selection and Local
Payoff Dynamics}
\label{sec:coupled_convergence}

This section establishes sufficient conditions for the
convergence of the coupled action-selection process and
the associated local action-payoff dynamics. The principal difficulty is that the effective local
interaction matrix $K_l(t)$ changes as neighboring agents
select different actions. Consequently, the local payoff
recurrence is time-varying, and a closed-form equilibrium
cannot be assumed before the interaction matrix converges.

\subsection{Local Action-Payoff Dynamics}
Consider a team of $L$ agents, each agent $l$ selects an
action from a finite feasible action set. For each candidate action $a$, define the geographic
and action-relation interaction factor
\begin{equation}
(JR)_l(a,t)
=
\frac{1}{L-1}
\sum_{j\in N_l}
J_{lj}R(a,a_j(t)).
\label{eq:JR_factor}
\end{equation}
Here $J_{lj}$ measures geographic coupling between
agents $l$ and $j$, and $R(a,a_j(t))$ measures the
relation between candidate action $a$ and the action
selected by agent $j$. The common action-dependence matrix $A$ has elements
$A(a_k,a)$, representing the dependence of candidate
action $a$ on the previous action $a_k$.
The local action-payoff update is
\begin{equation}
\lambda_l(a,t)
=
\lambda_l^D(a)
+
(JR)_l(a,t)
\sum_{k=1}^{K}
A(a_k,a)\lambda_l(a_k,t-1).
\label{eq:scalar_lambda_update}
\end{equation}
The first term represents direct mission demand match.
The second term represents the influence of previous
action payoffs, temporal action dependence, geographic
coupling, and action relations with neighboring agents.
Including previous action payoffs in the local update enables the QAET–QIG model from a static action-evaluation framework into a dynamic system with memory, causal dependence, and adaptive behavior.
Define the effective interaction matrix $K_l(t)$
by its entries:
\begin{equation}
K_l(a,a_k,t)
=
A(a_k,a)(JR)_l(a,t).
\label{eq:K_entry}
\end{equation}
For agent \(l\), the action-payoff vector at time \(t\) is
\[
\boldsymbol{\lambda}_l(t)
=
\begin{bmatrix}
\lambda_l(a_1,t)\\
\lambda_l(a_2,t)\\
\vdots\\
\lambda_l(a_{K},t)
\end{bmatrix}
\in\mathbb{R}^{18}.
\]
The previous action-payoff vector is
\[
\boldsymbol{\lambda}_l(t-1)
=
\begin{bmatrix}
\lambda_l(a_1,t-1)\\
\lambda_l(a_2,t-1)\\
\vdots\\
\lambda_l(a_{K},t-1)
\end{bmatrix}.
\]
Each component of the current vector is determined by
\[
\lambda_l(a,t)
=
\lambda_l^D(a)
+
\sum_{k=1}^{K}
K_l(a,a_k,t)\lambda_l(a_k,t-1).
\]
Thus, \(a\) indexes the current action being evaluated, while \(a_k\) indexes the previous action-payoff components.
The local update Equation~(\ref{eq:scalar_lambda_update}) can then be written as a vector in Equation~(\ref{eq:lambdaVectorUpdate}):
\begin{equation}
\boldsymbol{\lambda}_l(t)
=
\boldsymbol{\lambda}_l^D
+
K_l(t)\boldsymbol{\lambda}_l(t-1).
\label{eq:lambdaVectorUpdate}
\end{equation}
The matrix $K_l(t)$ is generally non-diagonal because
$A$ couples previous actions with candidate actions. During the planning iterations within a tactical day,
$J$, $A$, and $R$ are fixed. \(J\) is fixed because ship positions do not change. However, $K_l(t)$ can
change because the selected actions $a_j(t)$ change.
With fixed \(J,A,R\), the matrix \(K_l(t)\) also belongs to a finite set of possible matrices. For example, in the present scenario, $L=29$ and $K=18$, thus, $18^{29}$ is an upper bound on the number of possible joint action configurations, which is a finite.
For fixed $J$, $A$, and $R$, the matrix $K_l(t)$
is completely determined by the joint action configuration.
This does not imply that $K_l(t)$ converges.
The matrix may repeatedly switch among different
values. An additional condition is needed to prevent
persistent action switching.


\begin{theorem}
[Convergence of Interaction Matrices
and Local Payoff Vectors]
Consider the QAET--QIG local payoff dynamics
\begin{equation}
\boldsymbol{\lambda}_l(t)
=
\boldsymbol{\lambda}_l^D
+
K_l(t)\boldsymbol{\lambda}_l(t-1),
\label{eq:local_payoff_dynamics}
\end{equation}
where
\begin{equation}
K_l(a,a_k,t)
=
A(a_k,a)
\frac{1}{L-1}
\sum_{j\in\mathcal N_l}
J_{lj}R(a,a_j(t)),
\label{eq:local_interaction_matrix}
\end{equation}
and
\[
\mathcal N_l
=
\{j\ne l:J_{lj}\ne0\}.
\]
We impose the following sufficient conditions:

\textbf{Condition 1: Fixed planning environment.}
Within the planning period, $J$, $A$, $R$,
the feasible action sets, and the direct-demand vectors $\boldsymbol{\lambda}_l^D$ remain fixed. The temporal dependence matrix $A$ may be
asymmetric. The local payoff vectors and their temporal contributions may differ across agents and candidate actions.

\textbf{Condition 2: Finite action space.}
Each agent has finitely many feasible actions,
so the joint action configuration space
\begin{equation}
\mathcal C
=
\prod_{l=1}^{L}\mathcal A_l
\end{equation}
is finite.
Consequently, for fixed $J$, $A$, and $R$,
each interaction matrix $K_l(t)$ belongs
to a finite set of possible matrices.

\textbf{Condition 3: Convergence of the
interaction matrices.}
For every agent $l$, assume that the
interaction matrix converges:
\begin{equation}
\lim_{t\to\infty}K_l(t)=K_l^*.
\label{eq:K_limit_assumption}
\end{equation}
Because $K_l(t)$ takes values in a finite
set under Conditions 1 and 2, convergence
implies that there exists a finite iteration
$T_l$ such that
\begin{equation}
K_l(t)=K_l^*,
\qquad t\geq T_l.
\label{eq:K_eventual_stability}
\end{equation}
This condition stabilizes
the effective interaction matrix and does
not require a global potential function.

\textbf{Condition 4: Spectral stability of
the limiting interaction matrix.}
For each agent $l$, assume
\begin{equation}
\rho(K_l^*)<1,
\label{eq:K_contraction}
\end{equation}
where $\rho(K_l^*)$ is the spectral radius:
\begin{equation}
\rho(K_l^*)
=
\max_i|\mu_i(K_l^*)|,
\end{equation}
and $\mu_i(K_l^*)$ are the eigenvalues
of $K_l^*$.

Under Conditions 1--4, the following
properties hold:

\begin{enumerate}

\item For every agent $l$, the effective
interaction matrix becomes constant after
a finite number of iterations:
\begin{equation}
K_l(t)=K_l^*,
\qquad t\geq T_l.
\end{equation}

\item The local action-payoff vector
converges to a unique equilibrium:
\begin{equation}
\boldsymbol{\lambda}_l^*
=
(I-K_l^*)^{-1}
\boldsymbol{\lambda}_l^D.
\label{eq:lambdaEquilibrium}
\end{equation}

\item The local payoff converges from
any finite initial payoff vector:
\begin{equation}
\lim_{t\to\infty}
\boldsymbol{\lambda}_l(t)
=
\boldsymbol{\lambda}_l^*.
\label{eq:lambda_converges}
\end{equation}

\item After stabilization of $K_l(t)$, $\boldsymbol{\lambda}_l(t)$
converges
geometrically.

\end{enumerate}

\end{theorem}

\begin{proof}

\paragraph{Step 1: Finite action configurations.}

Since each agent has finitely many feasible
actions, the joint action configuration
space $\mathcal C$ is finite.
For fixed $J$, $A$, and $R$, the matrix
$K_l(t)$ is determined by the selected
actions of the other agents through
\begin{equation}
K_l(a,a_k,t)
=
A(a_k,a)
\frac{1}{L-1}
\sum_{j\in\mathcal N_l}
J_{lj}R(a,a_j(t)).
\end{equation}
Therefore, each agent's interaction matrix
can take only finitely many distinct values.
Finiteness alone does not imply convergence,
because action configurations may cycle.

\paragraph{Step 2: Finite-time stabilization
of the interaction matrices.}
By Condition 3, $K_l(t)$ converges to $K_l^*$.
Since $K_l(t)$ takes values in a finite set,
the sequence must eventually be constant.
Therefore, there exists a finite iteration
$T_l$ such that
\begin{equation}
K_l(t)=K_l^*,
\qquad t\ge T_l.
\end{equation}
Since $\rho(K_l^*)<1$, the matrix
powers satisfy
\begin{equation}
\lim_{r\to\infty}(K_l^*)^r=0.
\end{equation}
Consequently, the stabilized linear
recurrence converges from any finite
initial payoff vector to its unique
equilibrium:
\begin{equation}
\lim_{t\to\infty}
\boldsymbol{\lambda}_l(t)
=
\boldsymbol{\lambda}_l^*.
\end{equation}
The convergence is geometric, i.e., the asymptotic decay governed by the
eigenvalues of $K_l^*$, even when
$A$ and $K_l^*$ are asymmetric. 
\end{proof}

The conditions are the sufficient conditions. Condition 3 does not require a global
potential function or homogeneous agents.
Each agent retains its own direct-demand
vector, payoff history, and action-specific temporal dependencies. It does not prove that the implemented QAET--QIG unilateral action-selection rule
necessarily satisfies Condition 3. 
Condition 4 then guarantees stability of the
resulting linear payoff recurrence and convergence
to its unique equilibrium.
The theorem establishes sufficient conditions
for convergence of the interaction matrices
and local payoff vectors. This result does not require the temporal
contributions
\begin{equation}
\sum_{k=1}^{K}
A(a_k,a)\lambda_l(a_k,t-1)
\end{equation}
to be identical across agents or actions. 
The theorem also does not imply
nonnegativity of $\lambda_l(a,t)$.
Because the action-relation function
$R(a,a_j(t))$ can take either $+1$ or
$-1$, the interaction matrix $K_l(t)$
may contain negative entries.
Consequently, nonnegativity of the
local payoff vectors is not guaranteed,
even when the direct mission demands
are nonnegative.

\begin{theorem}[Global Interaction Convergence]
Consider a team of $L$ agents governed by the
QAET--QIG local action-payoff dynamics
\begin{equation}
\boldsymbol{\lambda}_l(t)
=
\boldsymbol{\lambda}_l^D
+
K_l(t)\boldsymbol{\lambda}_l(t-1),
\qquad l=1,\ldots,N.
\end{equation}
Suppose the preceding local convergence theorem
establishes that, for every agent $l$,
\begin{equation}
\lim_{t\to\infty}
\boldsymbol{\lambda}_l(t)
=
\boldsymbol{\lambda}_l^*.
\label{eq:cor_local_lambda}
\end{equation}
Assume that $J$, $A$, and $R$ remain fixed
during the planning iterations, and that
for every pair $l\ne j$, the action-dependent
coefficients
\begin{equation}
J_{lj}R(a_l(t),a_j(t))
A(a_k,a_l(t))
\end{equation}
converge for each $k=1,\ldots,K$.
Then the global interaction matrix $H(t)$
converges to a fixed matrix $H^*$:
\begin{equation}
\lim_{t\to\infty}H(t)=H^*.
\label{eq:cor_H_convergence}
\end{equation}
\end{theorem}

\begin{proof}
The off-diagonal entries of the global
interaction matrix are defined by
\begin{equation}
\begin{aligned}
H_{lj}^{\mathrm{raw}}(t)
={}&J_{lj}(t)R(a_l,a_j)A(a_l,a_j)\\
&\times
\frac{\lambda_l(a_l,t)+\lambda_j(a_j,t)}{2}.
\label{eq:cor_H_definition}
\end{aligned}
\end{equation}
By assumption, each action-dependent
coefficient converges. Since the
joint action space is finite and
$J$, $A$, and $R$ are fixed, these
coefficients take values in finite sets.
Their convergence therefore implies
eventual constancy.
Furthermore, by the local convergence
theorem,
\begin{align}
\lambda_l(a_l,t)
&\longrightarrow
\lambda_l^*(a_l) \notag \\
\lambda_j(a_j,t)
&\longrightarrow 
\lambda_j^*(a_j).
\end{align}
Since the sum contains finitely many
terms, each off-diagonal entry
$H_{lj}^{raw}(t)$ converges to a finite limit
$H_{lj}^{raw*}$.
Thus, every entry of $H(t)$ converges.
Because $H(t)$ has finite dimension,
entrywise convergence implies
\begin{equation}
\lim_{t\to\infty}
\|H_{raw}(t)-H_{raw}^*\|_F=0.
\end{equation}
Since
\begin{equation}
\|H_{raw}(t)-H_{raw}^*\|_2
\le
\|H_{raw}(t)-H_{raw}^*\|_F,
\end{equation}
it follows that
\begin{equation}
\lim_{t\to\infty}
\|H_{raw}(t)-H_{raw}^*\|_2=0.
\end{equation}
Therefore, the global interaction
matrix converges to $H_{raw}^*$.
\end{proof}

\subsubsection{Normalization of H:}

\begin{equation}
H(t)
=
\frac{H_{raw}(t)}
{\|H_{raw}(t)\|_F},
\label{eq:cor_H_convergence0}
\end{equation}
where \[
\|H_{\mathrm{raw}}(t)\|_F
=
\sqrt{\operatorname{Tr}\left(
(H_{\mathrm{raw}}(t))^{\mathsf T}H_{\mathrm{raw}}(t)
\right)}.
\]
and
\begin{equation}
H^*
=
\frac{H_{raw}^*}
{\|H_{raw}^*\|_F},
\label{eq:cor_H_convergence}
\end{equation}
where \[
\|H_{\mathrm{raw}}^*\|_F
=
\sqrt{\operatorname{Tr}\left(
(H_{\mathrm{raw}}^*)^{\mathsf T}H_{\mathrm{raw}}^*
\right)}.
\]
Consequently, the global measurement
operator also converges:
\begin{equation}
M_H(t)
\longrightarrow
M_H^*
=
(H^*)^T H^*.
\end{equation}

\begin{theorem}
[Action Diversity and Global Mediated Coherence]
\label{thm:diversity_cmed}
Consider a unilateral action update by
agent $l$ that increases action diversity
among its interacting neighbors through
the action-relation function $R$.
Through the temporal action-dependence
matrix $A$, increased action diversity
may create or strengthen positive
two-step mediated interaction pathways
in the global interaction matrix $H$.

Let $H=H(t)$ and $H'=H(t+1)$, with
$\|H\|_F>0$ and $\|H'\|_F>0$.
If the resulting increase in the total
mediated-pathway contribution sufficiently
offsets the change in Frobenius
normalization, such that
\begin{equation}
\sum_{i,j,k}
\left(
H'_{ij}H'_{jk}-H_{ij}H_{jk}
\right)
\geq
\frac{
\sum_{i,j,k}H_{ij}H_{jk}
}{
\|H\|_F^2
}
\left(
\|H'\|_F^2-\|H\|_F^2
\right),
\label{eq:cmed_sufficient_condition}
\end{equation}
then the global mediated coherence is
nondecreasing:
\begin{equation}
C_{\mathrm{med}}(H(t+1))
\geq
C_{\mathrm{med}}(H(t)).
\end{equation}
\end{theorem}

\begin{proof}
By the definition of mediated coherence,
\begin{equation}
C_{\mathrm{med}}(H)+1
=
\frac{
\sum_{i,j,k}H_{ij}H_{jk}
}{
\|H\|_F^2
}.
\end{equation}
Each product $H_{ij}H_{jk}$ represents
a two-step mediated interaction pathway
$i\rightarrow j\rightarrow k$.
Action differentiation through $R$,
together with the action-dependence
structure encoded by $A$, may create
or strengthen positive contributions
to these pathways.
Under the stated sufficient condition,
the change in total mediated-pathway
contribution offsets the change in
Frobenius normalization. Therefore,
\begin{equation}
\frac{
\sum_{i,j,k}H'_{ij}H'_{jk}
}{
\|H'\|_F^2
}
\geq
\frac{
\sum_{i,j,k}H_{ij}H_{jk}
}{
\|H\|_F^2
}.
\end{equation}
Consequently,
\begin{equation}
C_{\mathrm{med}}(H')
\geq
C_{\mathrm{med}}(H).
\end{equation}
\end{proof}

\begin{corollary}[Time-Dependent Quantum Team Value]
For $L=29$ agents, define the normalized
team wave function as
\begin{equation}
|\Psi(t)\rangle
=
\sum_{l=1}^{L}
c_l e^{-iE_lt}|l\rangle,
\qquad
c_l=
\frac{\lambda_l^*}
{\sqrt{\sum_{j=1}^{L}|\lambda_j^*|^2}}.
\end{equation}
The time-dependent Quantum Theoretical Value that is a special case of Equation~(\ref{eq:qtvt}):

\begin{align}
QTV(t)
&=\langle\Psi(t)|M_H(t)|\Psi(t)\rangle \notag \\
&=\sum_{l=1}^{L}\sum_{j=1}^{L}
c_l^*c_j e^{i(E_l-E_j)t}
[M_H(t)]_{lj},
\label{eq:qtvt}
\end{align}
where $M_H(t)=H(t)^{\mathsf T}H(t)$.

Thus, QTV captures individual agent
contributions and constructive or destructive
interference induced by relative phase evolution.
Mission demand is incorporated through
$\lambda_l^*$ without an additional demand
factor in $H_{raw}$.
\end{corollary}

\subsection{How Direct Mission-Demand $\lambda_l^D(a,t)$ is Computed}

The direct mission-demand payoff for agent $l$ considering candidate
action $a$ is defined as
\begin{equation}
\lambda_l^D(a,t)
=
C_l(a=a_r)\,
F_l(t)\,
\exp\left(
-\frac{d_{lr}(t)}{\lambda_D}
\right).
\end{equation}
Here, $C_l(a=a_r)$ represents whether agent $l$ is capable of
performing candidate action $a$ corresponding to mission requirement
$r$. The capability function is
\begin{equation}
C_l(a)
=
\begin{cases}
1, & \text{if agent $l$ is capable of performing action $a$},\\
0, & \text{otherwise}.
\end{cases}
\end{equation}
The quantity $F_l(t)$ represents the full readiness of agent $l$,
including fuel or availability, and is defined as
\begin{equation}
F_l(t)
=
\frac{f_l(t)}{100},
\end{equation}
where $f_l(t)$ is the full-readiness percentage. This is linked to agent's phase $e^{-iE_kt}$. 
For an active mission requirement $r$ requiring action $a_r$, the
geographic match between agent $l$ and requirement $r$ is
\begin{equation}
\exp\left(
-\frac{d_{lr}(t)}{\lambda_D}
\right),
\end{equation}
where $d_{lr}(t)$ is the great-circle distance between the current
location of agent $l$ and the location of mission requirement $r$, and
$\lambda_D$ is the geographic distance scale.
\subsection{How $J$ is computed}
$J$ represents the agent--agent coupling strength. It is
computed from the geographic distance between agents.
For agents $l$ and $j$, their geographic coordinates at
time $t$ are
\[
(\mathrm{lat}_l(t),\mathrm{lon}_l(t))
\quad\text{and}\quad
(\mathrm{lat}_j(t),\mathrm{lon}_j(t)),
\]
respectively, with latitude and longitude expressed in radians.
Define
\begin{equation}
\Delta\mathrm{lat}
=
\mathrm{lat}_j(t)-\mathrm{lat}_l(t),
\qquad
\Delta\mathrm{lon}
=
\mathrm{lon}_j(t)-\mathrm{lon}_l(t).
\end{equation}
The Haversine quantity~\cite{Sinnott1984} is
\begin{equation}
a_{lj}(t)
=
\sin^2\left(\frac{\Delta\mathrm{lat}}{2}\right)
+
\cos(\mathrm{lat}_l(t))
\cos(\mathrm{lat}_j(t))
\sin^2\left(\frac{\Delta\mathrm{lon}}{2}\right).
\end{equation}
The corresponding central angle is
\begin{equation}
c_{lj}(t)
=
2\arctan2
\left(
\sqrt{a_{lj}(t)},
\sqrt{1-a_{lj}(t)}
\right).
\end{equation}
The great-circle distance between agents is
\begin{equation}
d_{lj}(t)
=
R_{\oplus}c_{lj}(t),
\end{equation}
where $R_{\oplus}=3440.065~\mathrm{nmi}$ is the
Earth's mean radius expressed in nautical miles.
The coupling strength is then defined using an
exponential distance-decay function:
\begin{equation}
J_{lj}(t)
=
\begin{cases}
\exp\left(
-\dfrac{d_{lj}(t)}{\lambda_J}
\right), & l\neq j,\\[6pt]
0, & l=j,
\end{cases}
\end{equation}
where $\lambda_J$ is the characteristic
interaction-distance scale. In the current model,
$\lambda_J=1600~\mathrm{nmi}$.
Therefore, nearby agents have stronger coupling,
whereas distant agents have weaker coupling.
The resulting agent--agent coupling matrix is
\[
J(t)=
\begin{bmatrix}
0 & J_{12} & \cdots & J_{1,29}\\
J_{21} & 0 & \cdots & J_{2,29}\\
\vdots & \vdots & \ddots & \vdots\\
J_{29,1} & J_{29,2} & \cdots & 0
\end{bmatrix},
\]
where $L=29$ is the number of agents.
Because geographic distance is symmetric,
\begin{equation}
d_{lj}(t)=d_{jl}(t),
\end{equation}
the resulting coupling is also symmetric:
\begin{equation}
J_{lj}(t)=J_{jl}(t).
\end{equation}

Therefore, $J(t)$ is inherently symmetric and
does not require an additional symmetrization
operation.

\subsection{How R is Defined}
\label{sectionR}
$R$ is the
action--action relation matrix. Unlike $J(t)$, which changes
as agent locations change, $R$ is predefined and remains fixed
during the simulation.
For the 18 candidate actions,
\begin{equation}
\mathcal{A}
=
\{a_1,a_2,\ldots,a_{18}\},
\end{equation}
$R$ is an $18\times18$ matrix:

\begin{equation}
R=
\begin{bmatrix}
R_{11} & R_{12} & \cdots & R_{1,18}\\
R_{21} & R_{22} & \cdots & R_{2,18}\\
\vdots & \vdots & \ddots & \vdots\\
R_{18,1} & R_{18,2} & \cdots & R_{18,18}
\end{bmatrix}.
\end{equation}
The action relation is defined as
\begin{equation}
R(a,b)=
\begin{cases}
0, & a=b,\\
1, & a\neq b.
\end{cases}
\end{equation}
Thus, the diagonal elements are $R_{aa}=0$, meaning that two coupled agents performing the \textit{same action} receive a negative interaction contribution. The off-diagonal elements are $R_{ab}=1,\qquad a\neq b$, meaning that agents performing \textit{different actions} receive a
positive interaction contribution.
For example,
$R(\mathrm{MIW},\mathrm{MIW})=0$, whereas
$R(\mathrm{MIW},\mathrm{ASW})=1.$
The purpose of this relation matrix is to encourage
\textit{distributed participation and action diversity} among strongly coupled
agents, rather than encouraging all nearby agents to perform the same
action. This is the assumption of the model intended to promote functional diversification and reduce unnecessary redundancy.

\begin{figure*}[htbp]
\centering

\includegraphics[scale=0.6]{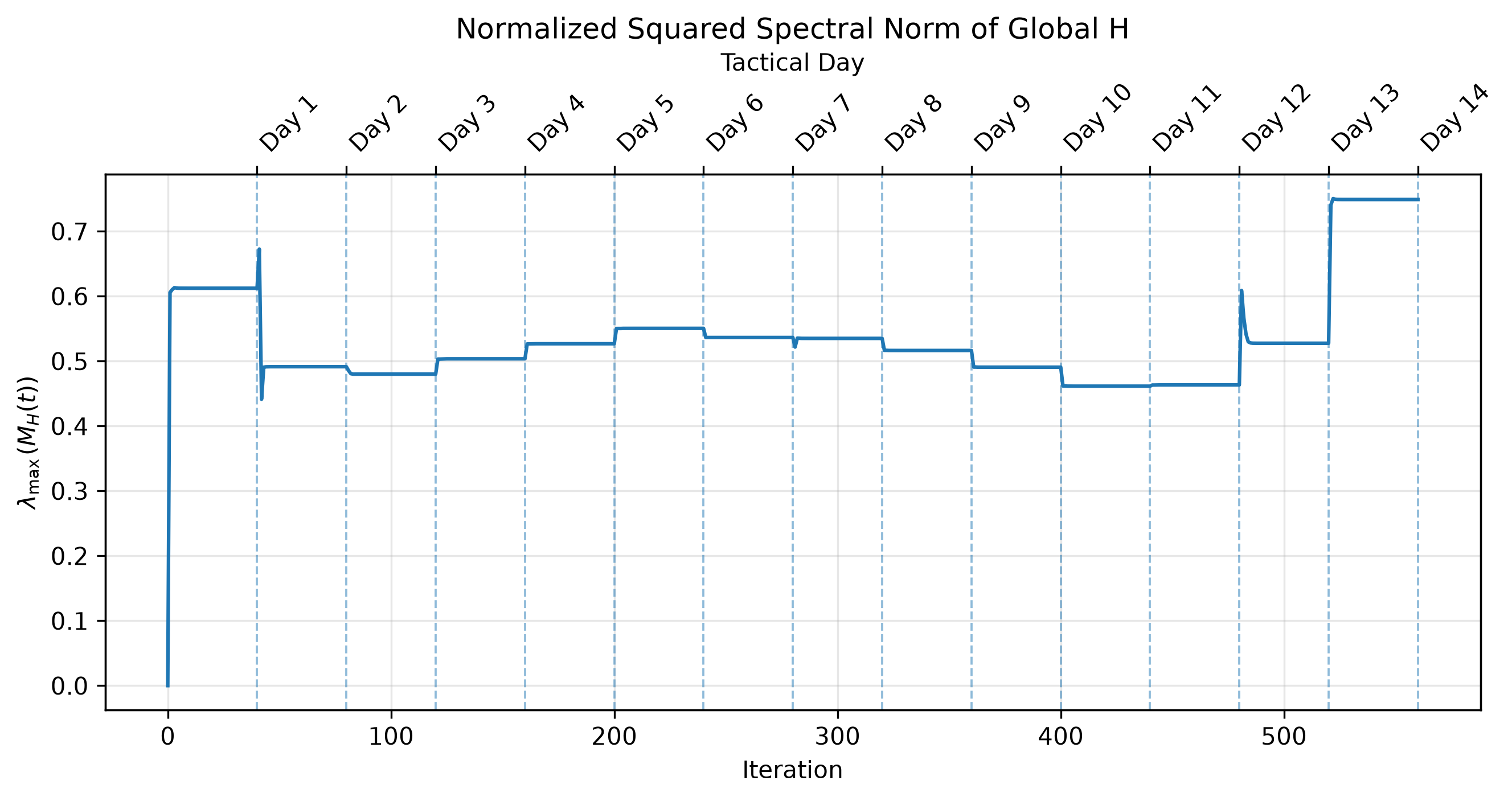}
\caption{
Spectral Norm in the Evolution.
}
\label{fig:spectralnorm}
\includegraphics[scale=0.6]{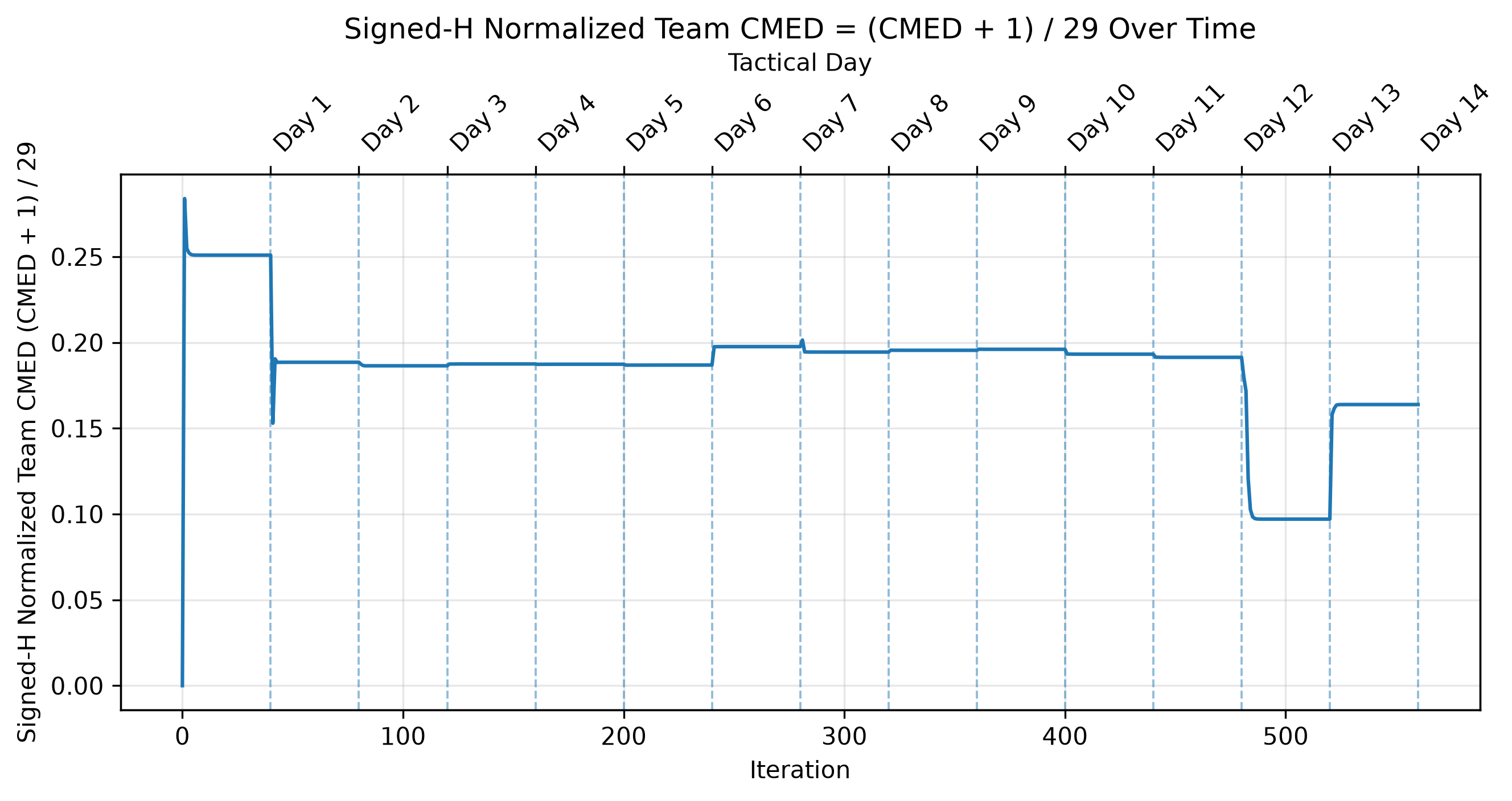}
\caption{
Normalized $\frac{Cmed+1}{L}$ in the Evolution
}
\label{fig:cmed}
\end{figure*}


\begin{figure*}[htbp]
\centering
\includegraphics[scale=0.6]{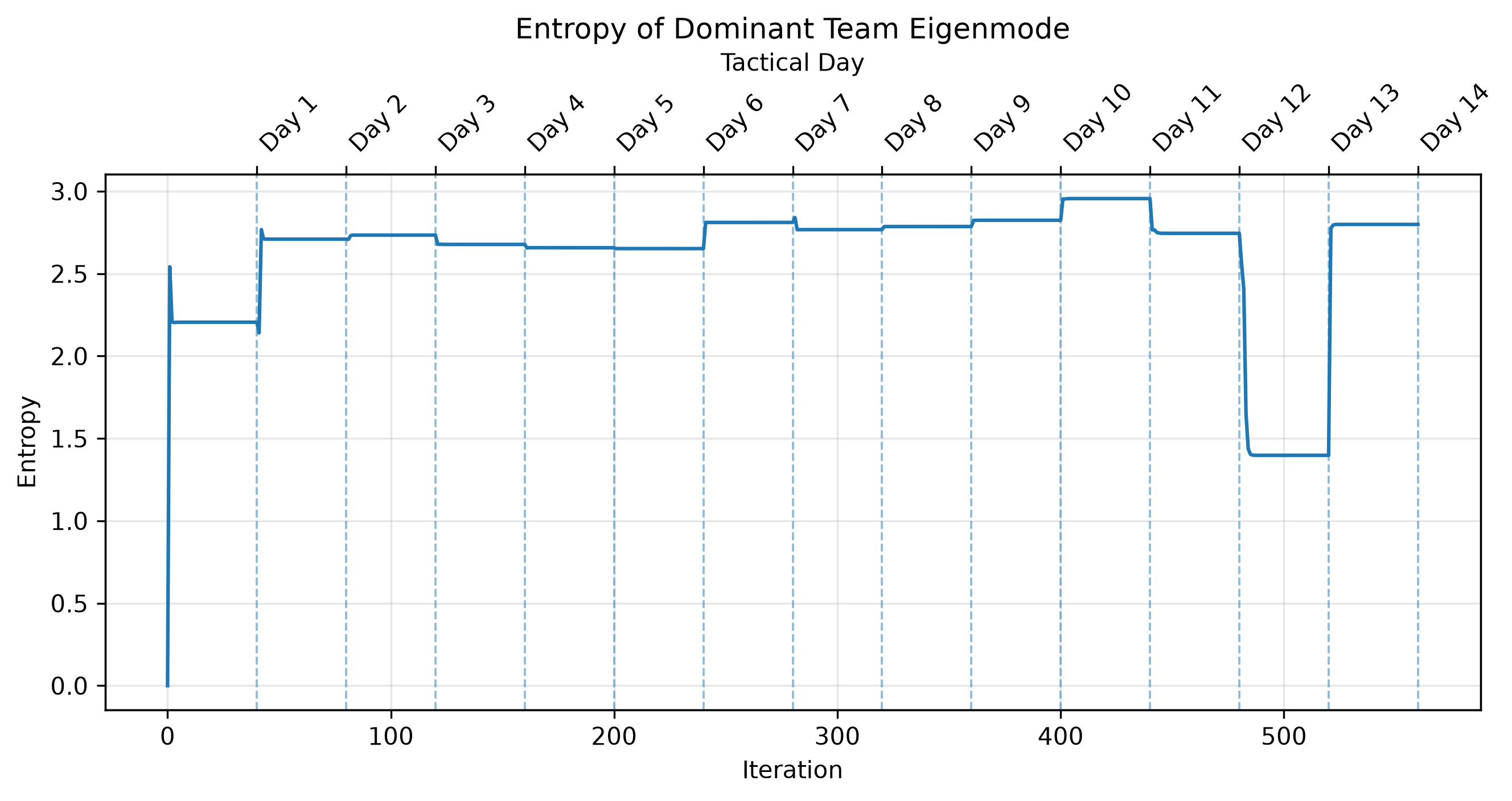}
\caption{
Entropy in the Evolution
}
\label{fig:entropy}
\end{figure*}

\begin{figure*}[htbp]
\centering
\includegraphics[scale=0.35]{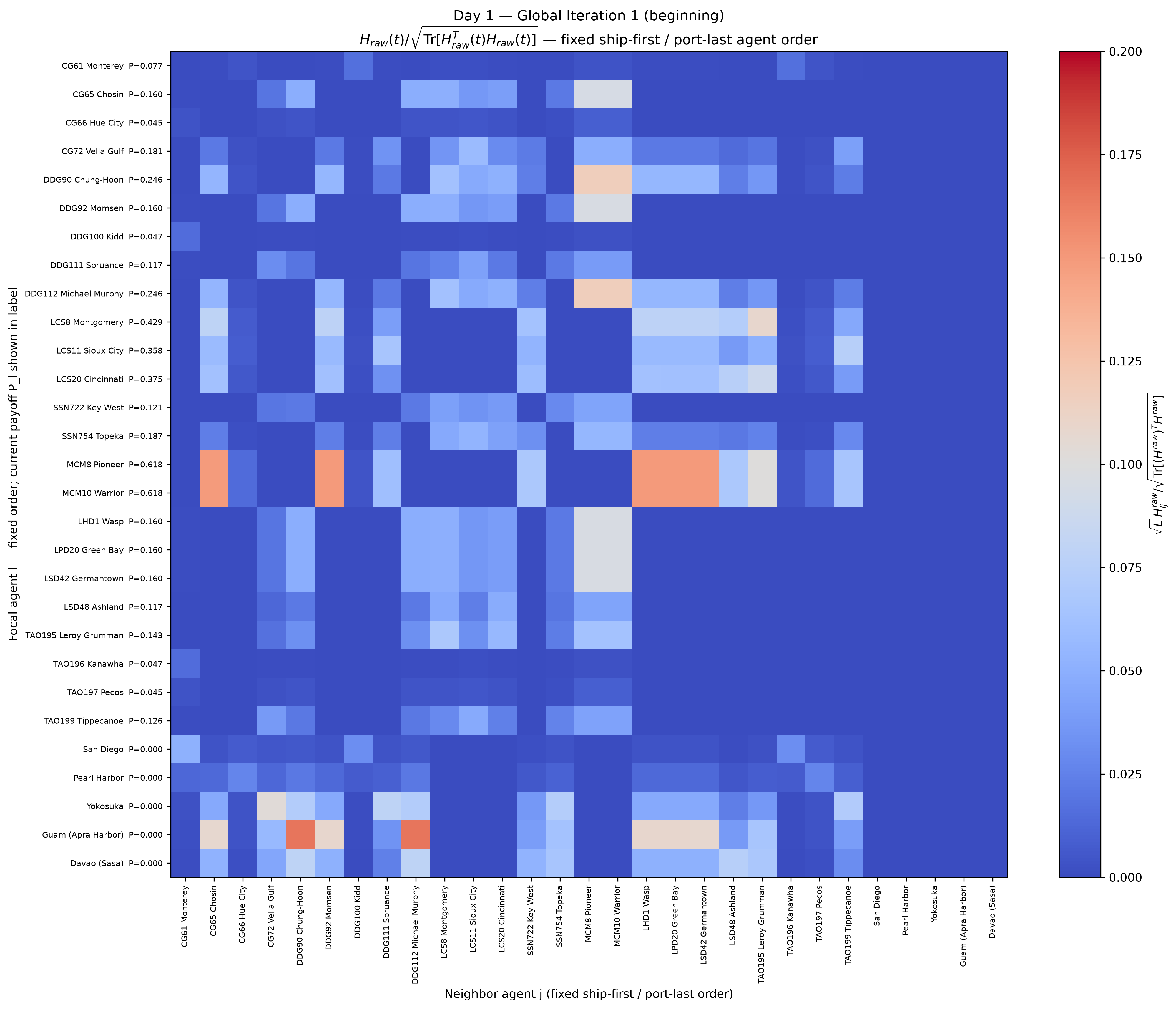}
\includegraphics[scale=0.35]{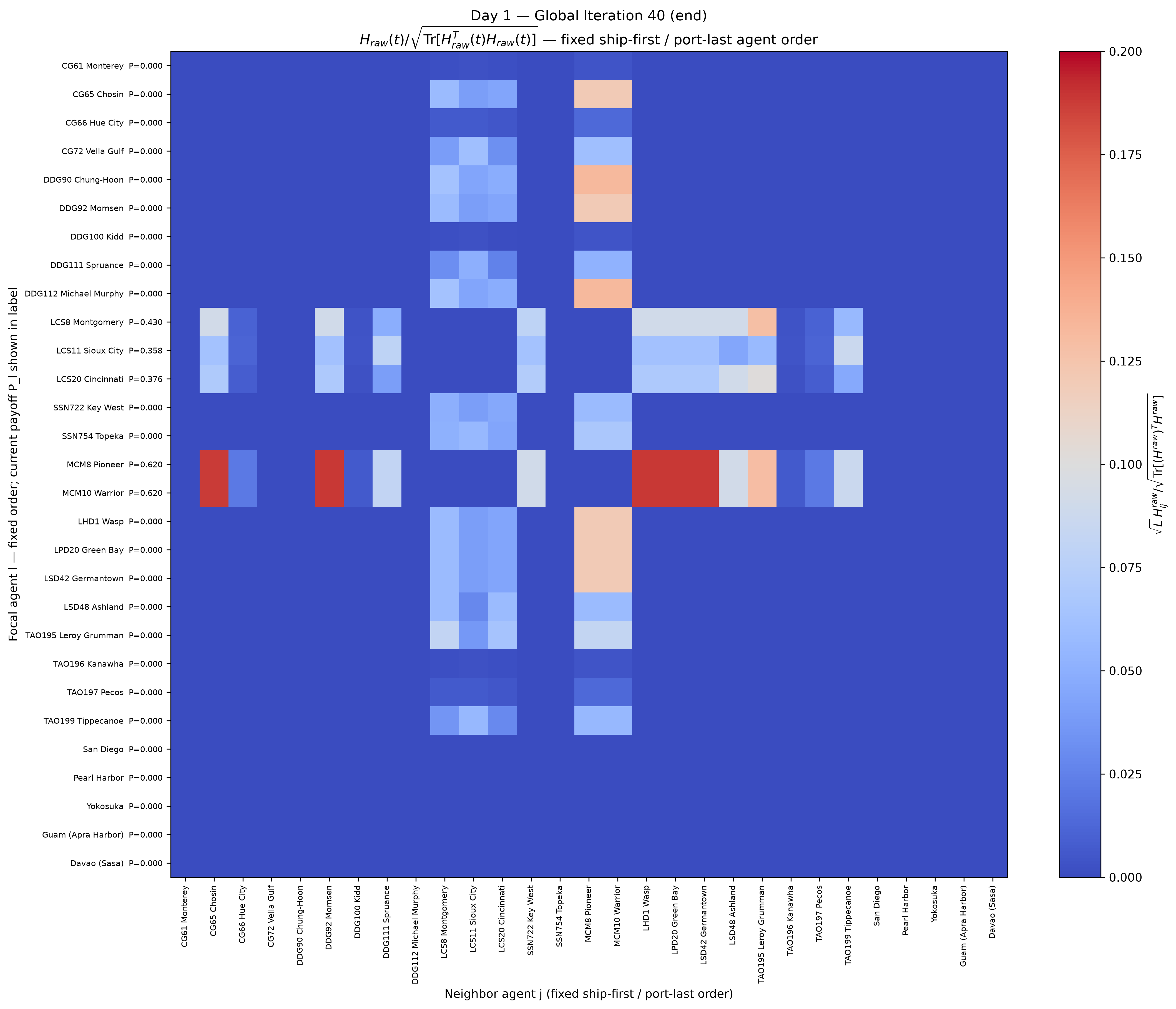}
\caption{
Kill Webs Heatmap for $t=1, Day \ 1$, $t=40, Day\ 1$
}
\label{fig:kill_webH1}
\end{figure*}

\begin{figure*}[htbp]
\centering
\includegraphics[scale=0.30]{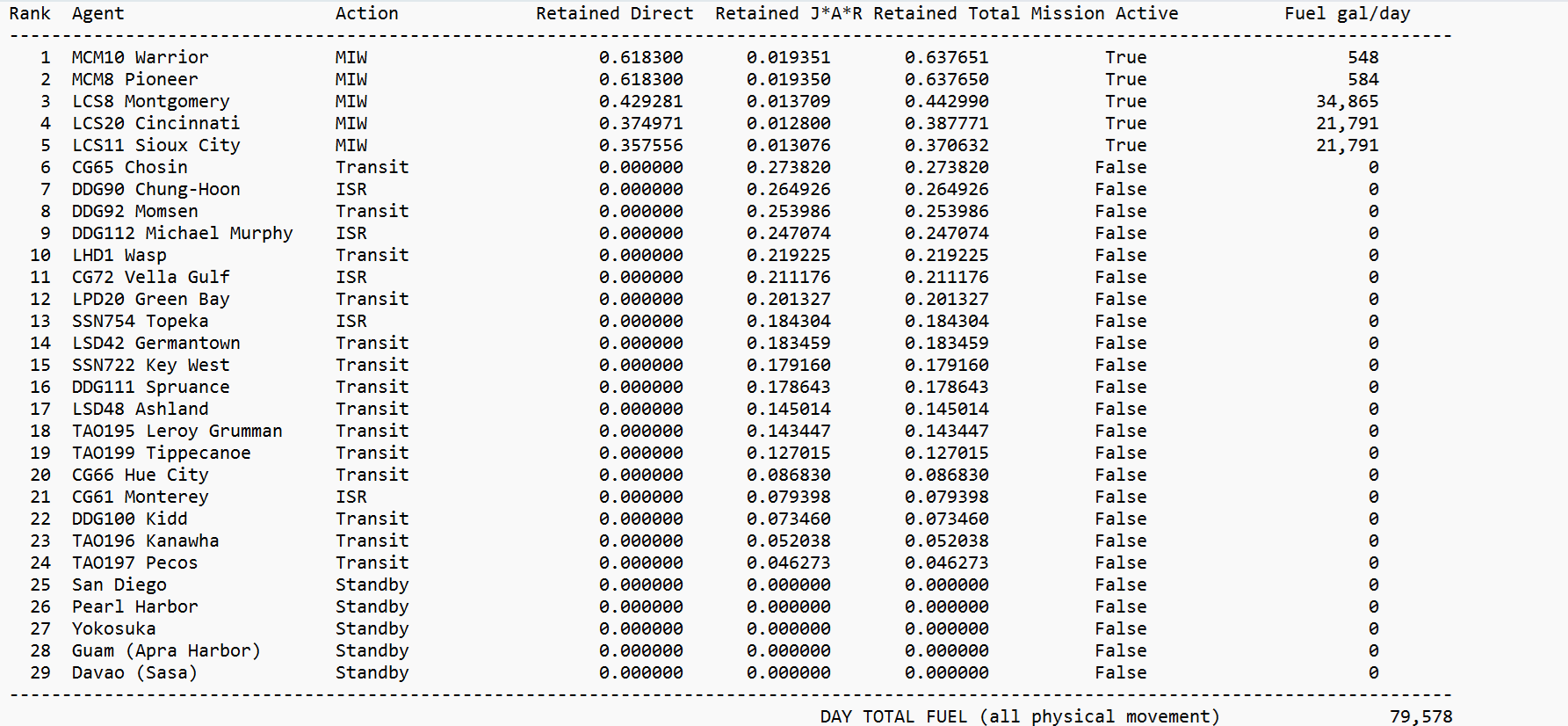}
\caption{
Day 1 Assignment of Agents After 40 Iterations
}
\label{day1assignment}
\end{figure*}

\subsection{Team Entropy}
Let $\mathbf{v}_1(t)$ denote the normalized eigenvector associated with the
largest eigenvalue of $M_H(t)$:
\[
M_H(t)\mathbf{v}_1(t)
=
\lambda_{\max}(t)\mathbf{v}_1(t),
\qquad
\sum_{l=1}^{L}|v_{1l}(t)|^2=1.
\]
The participation probability of agent $l$ in the dominant team mode is
\[
\lambda_l(t)=|v_{1l}(t)|.
\]
The team entropy is then defined as the Shannon entropy of the agent
participation probabilities:

\begin{equation}
Entropy_{\mathrm{team}}(t)
=
-\sum_{l=1}^{L}\lambda_l(t)\ln \lambda_l(t)
=
-\sum_{l=1}^{L}
|v_{1l}(t)|^2
\ln\!\left(|v_{1l}(t)|^2\right).
\label{entropy}
\end{equation}
For the present system of $L=29$ agents,

\[
0\leq Entropy_{\mathrm{team}}(t)\leq \ln(29).
\]
A lower entropy indicates that the dominant collective mode is concentrated
among a smaller number of agents, whereas a higher entropy indicates that
participation in the dominant mode is distributed more broadly across the
team.

\subsection{Comparison to Potential Game}
Potential games do not generally require homogeneous agents. However, the full QAET–QIG payoff does not automatically admit an exact potential because its temporal interaction contributions differ across agents and actions.
An exact potential \(V\) must satisfy, for every unilateral action change,
\[
\Delta_l\lambda_l=\Delta_l V.
\]
For a fixed-time game, the necessary and sufficient condition requires the cross-effects of unilateral action changes by any two interacting agents to be equal.
In QAET–QIG, these cross-effects contain
\[
\sum_k A(a_k,a)\lambda_l(a_k,t-1),
\]
which is generally different for each agent \(l\) and action \(a\). Consequently, symmetry of \(J\) and \(R\) alone does not ensure that the four-cycle condition~\cite{MondererShapley1996} holds.
A sufficient special case is
\[
\sum_k A(a_k,a)\lambda_l(a_k,t-1)=c(t)
\]
for all interacting agents and candidate actions. Under this assumption, the interaction payoff becomes a common multiple of the symmetric \(JR\) interaction, yielding an exact potential after including direct mission demand. Homogeneity is a sufficient simplifying condition, not a general requirement for potential games. 
Furthermore, local improvement does not guarantee potential improvement. An agent may increase its payoff, $\Delta\lambda_l>0$, while the global potential decreases, $\Delta V<0$.
Because local payoff histories evolve, even a potential function valid at one iteration may change at the next. Standard finite potential-game convergence arguments require a common potential that increases across accepted updates.
The symmetric \(JR\) interaction admits an exact potential, but this does not establish a potential for the complete QAET–QIG dynamics. 

\section{Discussion}

\textbf{Global Optimization:} Each day's planning and optimization are done independently with number of iteration = 40. Fig.~\ref{fig:spectralnorm} and Fig.~\ref{fig:cmed} both show that the global $QTV$ and $C_{med}$ converge in each scenario day as shown in Theorem 4 and 5. The trend is that the normalized spectral norm which is a upper bound for the global team $QTV$ increases when local and unilateral updates according to Equation~(\ref{eq:scalar_lambda_update}) or Equation~(\ref{eq:lambdaVectorUpdate}). Also shown in Fig.~\ref{fig:spectralnorm} and Fig.~\ref{fig:cmed}, during the 40 iterations of every day, the normalized $C_{med}$ is smaller than than $QTV$ as shown in Equation~(\ref{eq:qtvcmed}).
Fig.~\ref{fig:kill_webH1} show kill webs heatmaps for $Day \ 1$, $t=1,$ and $t=40$.
Fig.~\ref{day1assignment} shows the Day 1 assignment after 40 iterations. The
horizontal bands in  Fig.~\ref{fig:kill_webH1} show agents performing MIW have directed relationships with agents performing other actions. The vertical bands show other agents have directed relationships with the five MIW agents. The patterns are asymmetric patterns, indicating action dependence is directional in Fig.~\ref{fig:killmatrix}. Zero interactions within the MIW group show that the current definition of \(R\) assigns zero coupling to identical actions. Zero port relationships show the ports do not contribute to the displayed causal architecture at the time. Fig.~\ref{fig:kill_webH1} shows the comparison of evolution time $t=1$ and $t=40$ of $H(t)$ for Day 1 after the unilateral updates in Equation~(\ref{unilateral}). $t=40$ shows a distributed participation. The two MCM ships and three LCS ships show predominantly positive interactions with many ships and zero interactions among themselves since they are all assigned to perform MIW as shown in Fig.~{\ref{day1assignment}. MCM8 and MCM10 appear more specialized for the Day 1 MIW mission than the three LCS ships since they have higher total local payoffs. MCM ships can be more valuable for MIW even when their pairwise \(H\) interactions are zero. MCM8 and MCM10 are the principal MIW-capable agents in the Day 1 assignment, while LCS8, LCS11, and LCS20 provide additional MIW capacity. A positive \(H_{jk}(t)\) represents a reinforcing effective interaction from agent \(k\) to agent \(j\), determined by geographic coupling, action relationships, and temporal payoff dependence.\\
\begin{figure*}[htbp]
\centering
\includegraphics[scale=0.6]{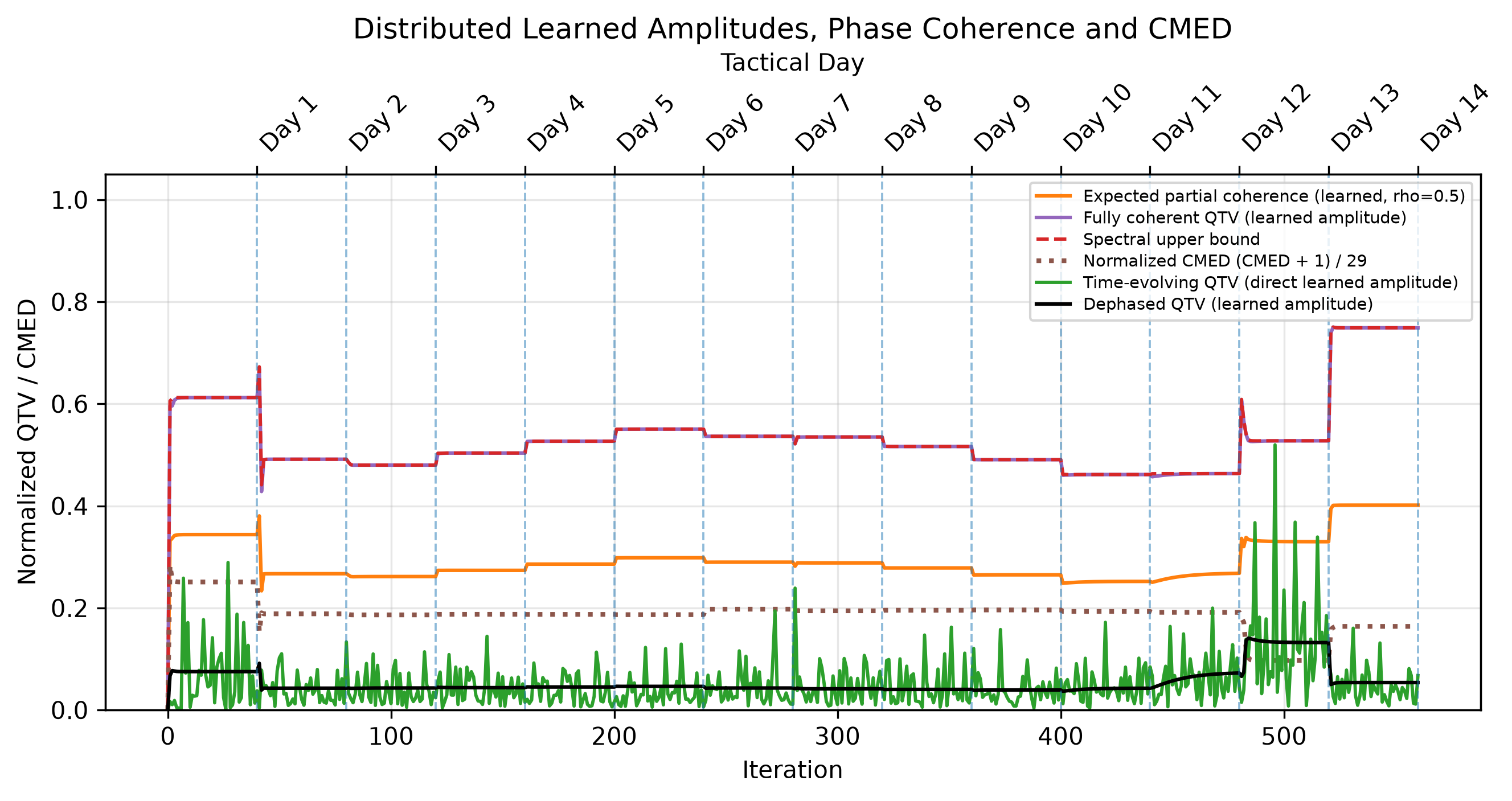}
\caption{
$QTV$ Comparison
}
\label{QTV_H_amplitude_coherence_comparison.png}
\end{figure*}

Fig.~\ref{QTV_H_amplitude_coherence_comparison.png} shows $QTV$ comparison with different conditions.  The spectral norm is the upper bound for $QTV$. The normalized $C_{med}$ is trending similarly with the spectral norm, however, lower than it according to Equation~(\ref{eq:qtvcmed}).
The wiggling green curve represents $QTV$ is time-evolving and time-dependent constructive and destructive because the agents' phases are different as shown in Equation~(\ref{eq:qtvt}).  
The superposition of agents represents uncertain availability of each agent because of, for instance, the fuel condition.
For each ship \(l\), you could define a readiness state
\begin{align}
|\phi_l(t)\rangle
&=
\cos(E_lt)|\mathrm{Available}\rangle
+
\sin(E_lt)|\mathrm{Unavailable}\rangle
\notag\\
&\longleftrightarrow
e^{-iE_lt}|\mathrm{Ship}\ l\rangle.
\label{eq:superavail}
\end{align}
This does not mean a physical ship is literally available and unavailable at the same time, however, means it has uncertainty about its readiness.
One knows each ship's action, geographic location, and calculated payoff, but one may not know its precise readiness relative to other ships, including:
\begin{itemize}
   \item fuel and ammunition availability,
   \item equipment readiness and maintenance status,
   \item timing of mission execution,
   \item communication availability,
 \item synchronization with complementary agents,
\end{itemize}
The quantum-inspired expression \(e^{-iE_lt}|\mathrm{Ship}\ l\rangle\) explicitly encodes such uncertainty by simultaneously representing the potential availability and unavailability of ship \(l\) when collaborating with other agents. Rather than imposing a deterministic binary availability state, this representation incorporates both possibilities into a time-dependent superposition. The relative phases among agents consequently give rise to constructive or destructive interference in the collective team value.
Since
\[
M_H(t)=H(t)^{\mathsf T}H(t),
\]
The black line computes
\begin{equation}
\overline{QTV}(t)=
\sum_{l=1}^{L}|c_l(t)|^2
\sum_{j=1}^{L}H_{jl}^2(t).
\label{eq:black}
\end{equation}
The black line shows $QTV$ without participation phases. This dephasing calculation removes the off-diagonal contributions that are essential to obtaining the dominant eigenvalue. Even if we use exactly the dominant eigenvector (i.e., $|c_l|^2$) as the amplitude vector, the off-diagonal contributions are lost in the dephasing line. So we can interpret the phase as representing an agent's availability cycle, then a full phase alignment means that when one agent is available, the other agents are also available. Equation~(\ref{eq:qtvt2}) shows its link to Equation~(\ref{eq:qtvt}).

\begin{align}
QTV(t)
={}&\underbrace{\sum_l |c_l(t)|^2[M_H(t)]_{ll}}
_{\text{Black curve}} \notag \\
&+2\sum_{l<j}c_l(t)c_j(t)[M_H(t)]_{lj} \notag \\
&\qquad\times\cos\left(
(E_l-E_j)t
\right).
\label{eq:qtvt2}
\end{align}
$
\langle\phi_l(t)|\phi_j(t)\rangle
=\cos((E_l-E_j)t),
$ from Equation~(\ref{eq:superavail}) naturally connects individual availability of agent to the collective $QTV$.
In other words, the individual availability uncertainty is encoded in the phase variable \(E_l\), whereas collective structural importance is encoded in the locally learned amplitude \(c_l(t)\).
We can analyze, however, may not be able to control phase alignment, i.e., the differences between \(E_l\) and \(E_j\) as follows:\\
\underline{Totally aligned}: \(\rho=1\)
Set all agents to the same frequency:
\[
E_1=E_2=\cdots=E_{29}=E_0.
\]
Then, for every pair,
\[
\cos((E_l-E_j)t)=1
\]
at all times.
Consequently,
\[
\begin{aligned}
QTV(t)
={}&\sum_l |c_l(t)|^2[M_H(t)]_{ll}\\
&+2\sum_{l<j}c_l(t)c_j(t)[M_H(t)]_{lj}.
\end{aligned}
\]
This corresponds to the line of "Fully Coherent QTV (H Amplitude)" in Fig.~\ref{QTV_H_amplitude_coherence_comparison.png}.\\
\underline{Half aligned}: \(\rho=0.5\)
For a particular pair of agents at time \(t>0\), we require
\[
\cos((E_l-E_j)t)=0.5.
\]
Since \(\cos(\pi/3)=0.5\), one possible choice is
\[
E_l-E_j=\frac{\pi}{3t}.
\]
This corresponds to the line of "Expected partial coherence (learned, rho=0.5)" in Fig. 10.
When $\rho=0.5$ and an agent is ready to perform the action for which it is capable, on average, 50\% of other agents are also ready to perform their respective actions. More precisely, when \(\rho=0.5\), agents exhibit partial coherence in their operational readiness, such that, on average, 50\% of the fully coherent collective interaction contribution is realized.
The relative phase represents the degree of temporal alignment between the agents' readiness to perform their respective actions.
In reality, randomly evolving phases, i.e., the wiggling green line, is a more reasonable modeling assumption for heterogeneous agent readiness. Agents may possess certain capabilities but may not always be ready to exercise them at full capacity. An agent's readiness may fluctuate because of resource limitations, workload, maintenance, communication delays, or environmental conditions.\\
\textbf{Distributed Participation:} Fig.~\ref{fig:entropy} shows the global entropy defined in Equation~(\ref{entropy}) are relatively high, indicating stronger distributed participation of agents in these days where the spectral norm spread out to different agents.
Note that this is a different measure from the spectral norm itself in Fig.~\ref{fig:spectralnorm} which is an indication of how effective such a distributed participation might be. Fig.~\ref{fig:spectralnorm} shows that when the spectral mass concentrates on the leading eigenvalue, \(M_H^\ast\) becomes effectively towards rank-1, indicating that the causal geometry leads to a single coherent pathway, allow all the CSOAs collaborate more effectively. 

Fig.~\ref{Amplitude_vectors_v70_t0040.png} shows the participation amplitudes (the radii of the tori) of agents or importance of each individual agent distributively learned and adapted from initial evenly distributed amplitudes for Day 1 at Iteration 40. 
Each agent maintains a learned participation amplitude \(c_l(t)\). 
The distributed learning objective is to approximate the dominant eigenvector of
\[
M_H(t)=H^{\mathsf T}(t)H(t).
\]
An agent can learn its importance to the collective without necessarily being certain of its own availability or that of other agents.
Therefore,  \(c_l(
t)\) is the locally learned estimate of the absolute value of the \(l\)-th component of the dominant eigenvector of \(H^{\mathsf T}H\).
\begin{figure*}[htbp]
\centering
\includegraphics[scale=0.4]{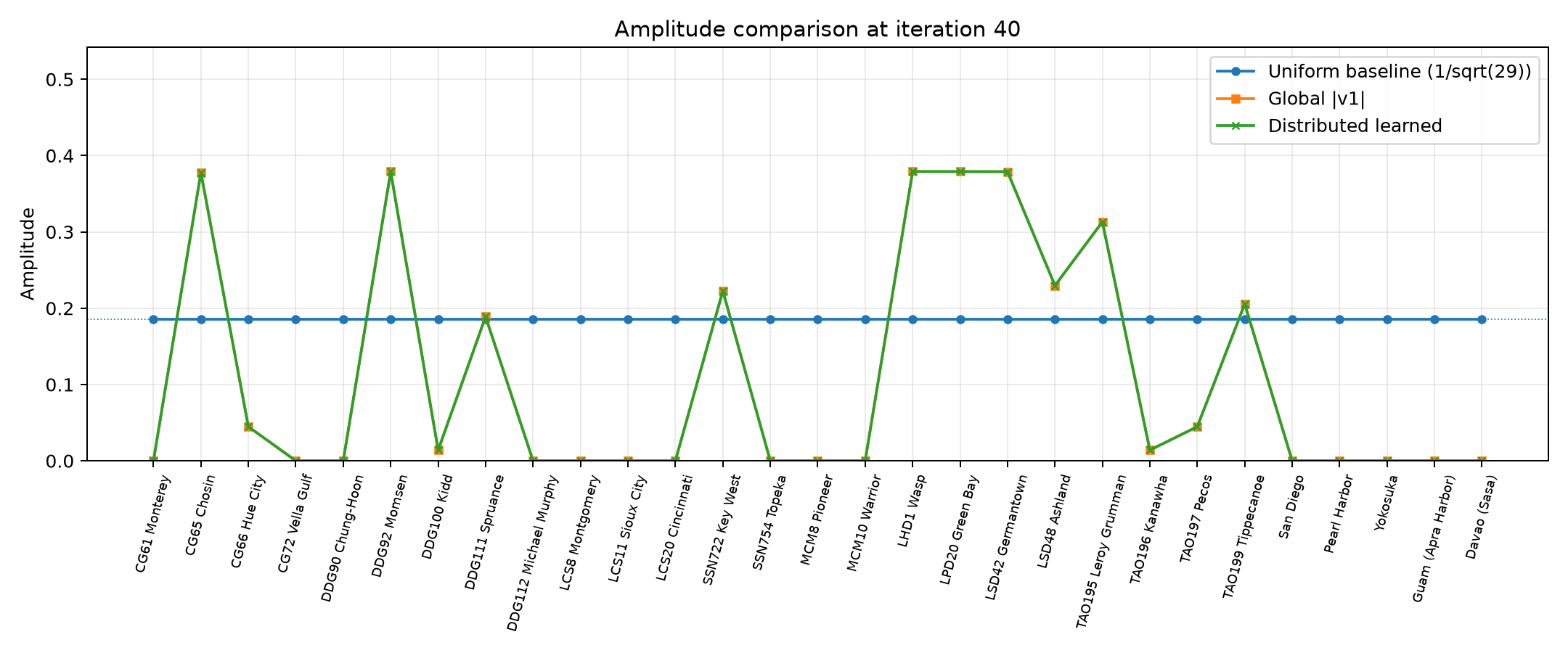}
\caption{
Amplitude  for Day 1 and Iteration 40
}
\label{Amplitude_vectors_v70_t0040.png}
\end{figure*}\\
\textbf{Load Balancing:}
The unilateral updates in Equation~(\ref{unilateral}) can be interpreted as
self-interested moves, since Agent $l$ selects an action that improves its
individual payoff. The $JAR$ interaction encourages Agent $l$ to
differentiate its action from those of strongly coupled neighboring agents
while preserving mission relevance. This increases its unique causal
participation and promotes load balancing across the team.\\
\textbf{Signature Reduction:} Though the structure $H$ fixed in Table~\ref{fig:killmatrix} decides how the $QTV$ can potentially be, however, we show that the global $QTV$ can increase and converge with the unilateral and local updates. The entropy of the participation degree $\vec{\lambda}$ of the original CSOAs is relatively large and stable in Fig.~\ref{fig:entropy}, indicating the performance of the whole cooperation improves without increasing the signature.

\section{Conclusion}
In this paper, we show a QAET-QIG framework, where a repeated measurement, i.e., updating $H$ 
in a combined QAET and QIG process. The unilateral updates contribute to a global optimization in a peer-to-peer network with limited local communication.
The use case wargame construct can potentially improve traditional cooperation processes. The improvement is measured in the values of distributed participation, load balancing, and signature reduction with mixed CSOA agents. We show the structural potential is mathematically calculated from the evolving causal architecture, whereas the phase-dependent $QTV$ illustrates uncertainty in realizing that potential.

\section*{Acknowledgment}
The authors would also like to thank the Naval Research Program at the Naval Postgraduate School. The views are those of the authors and should not be interpreted as representing the official policies, either expressed or implied of the U.S. Government.

\end{document}